\documentclass[a4paper,fleqn]{cas-sc}

\usepackage[numbers,sort&compress]{natbib}

\newcommand{\doi}[1]{\url{https://doi.org/#1}}
\usepackage[version=4]{mhchem}
\usepackage{caption}
\usepackage{subcaption}
\usepackage{float}
\usepackage{chngcntr}
\usepackage{xcolor}
\usepackage{csquotes}
\usepackage{algorithm2e}
\usepackage{array}

\begin{document}
\setlength{\emergencystretch}{3em}
\let\WriteBookmarks\relax
\def\floatpagepagefraction{1}
\def\textpagefraction{.001}

\shorttitle{Large-scale Unified Integration and Structural Archive of Solid-State Electrolyte Databases Enabled by Retrieval-Augmented Generation (RAG)}

\shortauthors{I.G.I. Iwakiri \textit{et al.}}

\title [mode = title]{Large-scale Unified Integration and Structural Archive of Solid-State Electrolyte Databases Enabled by Retrieval-Augmented Generation (RAG)}

\author[1,2]{Igor Gabriel Ito Iwakiri}[type=editor,
                        orcid=0000-0001-9889-8258]

\cormark[1]

\ead{igor@iwakiri.eu}

\credit{Conceptualization, Methodology, Data Analysis, Software, Writing}

\author[1,5]{Luana P. Queiroz}[type=editor,
                        orcid=0000-0003-3092-8136]

\ead{luanaqu@stud.ntnu.no}

\credit{Software, Writing}

\author[6]{Rafael {Bessa Loureiro}}[type=editor,
                        orcid=0000-0002-2404-0643]
\ead{r.bessaloureiro@surrey.ac.uk}
\credit{Software, Review}

\author[2]{Nuno M. Delgado}[type=editor,
                        orcid=0000-0003-0601-8570]

\ead{nuno.delgado@simoldes.com}

\credit{Conceptualization, Review}

\author[3,4]{Amaro G. {Barreto Jr.}}[type=editor,
                        orcid=0000-0001-8238-2310]

\ead{amaro@eq.ufrj.br}

\credit{Conceptualization, Review}

\author[6,7]{Erick Giovani Sperandio Nascimento}[type=editor,
                        orcid=0000-0003-2219-0290]

\ead{erick.sperandio@surrey.ac.uk}

\credit{Conceptualization, Review}

\author[1]{Idelfonso B. R. Nogueira}[type=editor,
                        orcid=0000-0002-0963-6449]

\ead{idelfonso.b.d.r.nogueira@ntnu.no}

\credit{Conceptualization, Review}

\affiliation[1]{organization={Chemical Engineering Department of the Norwegian University of Science and Technology},
    addressline={Gløshaugen},
    city={Trondheim},
    country={Norway}}

\affiliation[2]{organization={Simoldes Plásticos},
    addressline={R. Comendador António da Silva Rodrigues 165},
    city={Oliveira de Azeméis},
    postcode={3720-502},
    country={Portugal}}

\affiliation[3]{organization={Escola de Química, EPQB},
    addressline={Universidade Federal do Rio de Janeiro, P.O. Box 68542},
    city={Rio de Janeiro, RJ},
    postcode={21941-909},
    country={Brazil}}

\affiliation[4]{organization={Programa de Engenharia Química, PEQ/COPPE},
    addressline={Universidade Federal do Rio de Janeiro, PO Box 68502},
    city={Rio de Janeiro, RJ},
    postcode={21941-972},
    country={Brazil}}

\affiliation[5]{organization={LSRE-LCM, ALiCE},
            addressline={Faculty of Engineering, University of Porto, Rua Dr. Roberto Frias},
            city={Porto},
            postcode={4200-465},
            country={Portugal}}

\affiliation[6]{organization={Surrey Institute for People-Centred AI, School of Computer Science and Electronic Engineering, Faculty of Engineering and Physical Sciences},
            addressline={University of Surrey},
            city={Guildford},
            postcode={GU2 7XH},
            country={UK}}

\affiliation[7]{organization={Stricto Sensu Department},
addressline={SENAI CIMATEC University},
city={Salvador},
postcode={41650-010},
country={Brazil}}

\cortext[cor1]{Corresponding author}


\begin{abstract}
The development of solid-state electrolytes (SSEs) is increasingly driven by data-centric screening and machine-learning approaches, yet the experimental conductivity record remains difficult to reuse at scale because it is fragmented and often not machine-linkable to a specific crystal structure. Generalist databases such as the Materials Project (MP) provide curated structures and computed descriptors, but typically lack experimentally measured ionic conductivities. Conversely, specialist SSE datasets curate conductivity measurements but frequently provide only coarse or inconsistent structural descriptors (\textit{e.g.} family labels, space group), leaving it ambiguous which polymorph a reported conductivity pertains to.

Here, we address this bottleneck by harmonizing three open experimental SSE conductivity datasets against MP, creating a merged corpus in which each retained conductivity measurement is explicitly linked to a unique MP identifier and annotated with a tiered, transparent confidence label. The resulting dataset comprises 3106 measurements mapped onto 303 distinct MP entries. Of these, 554 entries fall into high-confidence tiers (T1--T3), while a broader set of lower-confidence matches (T4) is retained to preserve chemical coverage.

A statistical analysis shows that the structure-assigned subset is dominated by oxide and sulfide families central to contemporary SSE research, reproduces expected conductivity trends across structural families, and quantifies key limitations. Finally, we demonstrate a simple retrieval-augmented query interface combining semantic search with deterministic ranking to explore the conductivity landscape in a numerically grounded manner. Overall, we deliver a reusable, structure-anchored SSE conductivity dataset and a generalizable blueprint for converting experimentally reported properties into interoperable, machine-readable links to large-scale materials repositories.
\end{abstract}

\maketitle

\section{Introduction}
Interest in solid electrolytes (SEs) dates back approximately 200 years to the work of Michael Faraday, with a period of rapid development in the 1960s \cite{zhao2020designing}. In the last decade, SEs have re-emerged as a materials class of notable scientific and commercial interest, standing at the heart of all-solid-state batteries (ASSBs) \cite{famprikis2019fundamentals}. These emerging electrochemical energy storage systems promise advantages over conventional lithium-ion batteries (LIBs), including enhanced safety due to the non-flammable nature of the SEs, as well as the potential for higher energy and power densities \cite{zhao2020designing, janek2023challenges}. The shift to ASSBs is considered a realistic advancement, with theoretical calculations suggesting a potential specific energy of up to $393 \text{ Wh } \text{kg}^{-1}$ and an energy density of $1{,}143$ $\text{Wh } \text{L}^{-1}$ \cite{janek2023challenges}. However, the core challenge hindering widespread commercial viability is the limited ionic conductivity of many SEs at room temperature (RT), a property that governs charge and discharge rates \cite{zhao2020designing, therrien2025obelix}. While some sulfide-based conductors have achieved ionic conductivities comparable to liquid electrolytes (in the order of $1 \text{ mS } \text{cm}^{-1}$), the discovery of materials with the full suite of required properties, including sufficiently high ionic conductivity, stability against its alkali metal, and suitable mechanical properties, requires a dramatic shift from traditional trial-and-error methods \cite{therrien2025obelix, zhao2020designing, yu2025data}. The high complexity of the materials space makes the exploration and screening of high-performance SEs difficult, as conventional experimental methods and theoretical computations for exhaustive material search are time- and resource-consuming \cite{yang2024dynamic, mishra2023exploring}. The transport parameters themselves are not easy to be obtained. A mechanistic model of a Li/LiPON/\ce{LiCoO2} battery was used in a parameter estimation routine in order to identify its material properties \cite{Iwakiri2024model}, while the relation between diffusion coefficient and ionic conductivity, for which the Nernst-Einstein equation does not hold in solid electrolytes, was learned by feedforward neural networks and symbolic regression \cite{Iwakiri2025diffusion}.

The increasing relevance of SEs in literature is matched by a corresponding demand for robust, machine-readable databases capable of supporting high-throughput and data-driven approaches \cite{yang2024dynamic}, enabling standardized workflows and persistent identifiers that will unlock automated querying, cross-database integration, and provenance tracking. The Materials Genome Initiative (MGI), launched in 2011, endorsed the ambition to computationally predict the existence and basic properties of essentially every single material \cite{armiento2020database}. The resulting trend integrates computational materials science with information technology, spurring the development of resources such as the Materials Project \cite{armiento2020database, jain2013commentary}. Databases are a necessary consequence of modern research, which provides large amounts of digital data that require homogeneous and coherent organization for efficient computer processing and new scientific inferences \cite{grazulis2012crystallography}. Despite this shift, the existing data landscape for solid electrolytes is severely fragmented and inconsistent. Data on critical properties like ionic conductivity are scattered across different scientific papers, and materials frequently lack standardized reporting or unique identifiers. A central challenge in data utilization is the ambiguity concerning the material's identity: a single stoichiometric formula can represent multiple distinct crystal structures, each with drastically different electrochemical behavior. Furthermore, literature reports often use different conventions or omit essential metadata. This fragmentation and lack of standardization make it exceedingly difficult to combine data from different sources for comprehensive analysis. More broadly, this reflects a well-recognized challenge in experimental materials data: the lack of standardized, machine-readable identifiers and annotations that enable unambiguous cross-study and cross-database linking. The same need is found in other fields. In smart water systems, for instance, the flow and pressure readings of a network of sensors have to be stored and made available online before they can be used to reduce the losses of the supply network \cite{Sanchez2020water}.

In the materials science domain, the database ecosystem can be broadly divided into generalist and specific platforms. Generalist databases, such as the widely-used, open-access Materials Project (MP), the Crystallography Open Database (COD), and the proprietary Inorganic Crystal Structure Database (ICSD), offer vast collections of structural and computed material properties \cite{armiento2020database}. The Materials Project, for instance, provides an open dataset generated via high-throughput computing to uncover the properties of inorganic materials \cite{jain2013commentary}, currently holding computed data for more than 70,000 materials and millions of associated properties \cite{ye2018harnessing}, and offering a high level of uniformity and versatility. However, these generalist platforms often do not prioritize, or systematically include, the key experimentally verified solid-state electrolyte properties, such as ionic conductivity, that are crucial for materials screening. Conversely, specific SSE databases, like the Dynamic Database of Solid-State Electrolytes (DDSE) \cite{yang2024dynamic}, the Liverpool Ionics (LiIon) Dataset \cite{hargreaves2023database}, the OBELiX dataset \cite{therrien2025obelix}, and the dataset from Shon et al. (2023) \cite{shon2023extracting}, focus on gathering these relevant experimental properties. While invaluable, these databases are typically smaller, lack uniformity, and do not provide the wealth of pre-calculated theoretical and structural descriptors found in generalist platforms. For instance, many experimental SSE databases contain limited structural information: the DDSE and Shon and Min databases contain only a qualitative structure description for some materials, the LiIon dataset only includes the structural family, and the Laskowski dataset \cite{Laskowski2023} is limited to space group information, making it difficult to train ML models that require a full crystal description \cite{therrien2025obelix}. A high-level comparison of these database types is provided in Table \ref{tab:database_comparison} below.

\begin{table*}[htbp]
    \centering
    \footnotesize
    \setlength{\tabcolsep}{4pt}
    \caption{Comparative Overview of Select Material Databases}
    \label{tab:database_comparison}
    \setlength{\tabcolsep}{3.1pt}
    \begin{tabular}{>{\raggedright\arraybackslash}p{0.135\linewidth}>{\raggedright\arraybackslash}p{0.155\linewidth}>{\raggedright\arraybackslash}p{0.105\linewidth}>{\raggedright\arraybackslash}p{0.145\linewidth}>{\raggedright\arraybackslash}p{0.17\linewidth}>{\raggedright\arraybackslash}p{0.195\linewidth}}
        \toprule
        \textbf{Database} & \textbf{Primary Content Focus} & \textbf{Access} & \textbf{Source of Data} & \textbf{Key Distinguishing Feature} & \textbf{Limitation (for SSE conductivity reuse)} \\
        \midrule
        Materials Project (MP) \cite{ye2018harnessing,armiento2020database}
        & Inorganic crystalline solids and Molecular Species \cite{spotte2023database}
        & Open
        & High-throughput DFT (Computational)
        & Massive scale and consistent theoretical properties
        & Typically lacks curated experimental ionic conductivity and measurement metadata \\
        \hline
        ICSD \cite{hellenbrandt2004inorganic,zagorac2019recent}
        & Inorganic Crystal Structures (since 1913)
        & Restricted (Commercial)
        & Experimental
        & Exhaustive collection of experimental inorganic structures
        & Paywalled/licensing constraints and limited functional property coverage (\textit{e.g.}, conductivity) \\
        \hline
        Crystallography Open Database (COD) \cite{grazulis2012crystallography}
        & Crystal Structures (small to medium unit cells)
        & Open
        & Experimental
        & Open-access, collaborative structure repository
        & Structure-centric with sparse/heterogeneous transport-property metadata and identifiers across domains \\
        \hline
        DDSE \cite{yang2024dynamic,yang2024user}
        & Inorganic and Polymer SSEs (various cations)
        & Restricted
        & Experimental and Computational
        & Dynamic data mining from experimental reports
        & Often incomplete or non-unique structure identifiers and inconsistent reporting across sources \\
        \hline
        OBELiX \cite{therrien2025obelix}
        & Lithium Solid-State Electrolytes
        & Open
        & Expert-Curated Experimental ACIS
        & Curated experimental $\sigma_{RT}$ with crystal structure (CIFs)
        & Limited scope and uneven availability of full structure/metadata across entries \\
        \hline
        LiIon Dataset \cite{hargreaves2023database,durdy2023liverpool}
        & Lithium-ion Conductors
        & Open
        & Expert-Curated Experimental ACIS
        & Focus on Li-ion conductivity measured by AC impedance spectroscopy
        & Structural descriptors are frequently coarse (\textit{e.g.}, family-level), limiting polymorph-resolved linking \\
        \bottomrule
    \end{tabular}
\end{table*}

This scenario of mislabeled or ambiguous data, where a chemical composition may correspond to different phases or doped variants without addressing its underlying crystal structure (\textit{e.g.} lattice parameters, space group, and even atomic positions or partial occupancy) \cite{therrien2025obelix, mishra2023exploring} ends up undermining data-intensive research that often depends on datasets that are not only large, but also structured, curated, and machine-readable, with explicit identifiers and minimal contextual metadata. Such infrastructure is required for information retrieval, systematic comparison across studies, reproducible meta-analysis, theory-experiment benchmarking, and, most recently, to enable natural-language, query-driven access to materials data through retrieval-based AI assistants, leveraging data-driven materials research and supporting large-scale screening and hypothesis generation \cite{ye2018harnessing} while answers still remain traceable to specific records and sources.

Another emerging use of such curated, machine-readable datasets with unambiguous material identifiers is machine learning (ML) \cite{hargreaves2023database}, which can be used both as a promising tool to accelerate candidate prioritization in high-throughput screening workflows \cite{yang2024dynamic} and for property prediction, aiming to learn structure-property relationships and therefore estimate properties that are critical for the device performance - such as ionic conductivity \cite{yu2025data, mishra2023exploring}.

The value of a materials database also depends on the application it serves. Candidate solid electrolytes have been screened by applying statistical learning to the data available in the literature \cite{Sendek2017}. In adsorption, deep neural networks were coupled to metaheuristic optimization in order to select the material and the operating conditions of the process simultaneously \cite{Regufe2021adsorption, Nogueira2022nested}. It is also possible to report the solution as a feasible operating region instead of a single optimal point, as done in the referred material screening \cite{Nogueira2022nested} and for a True Moving Bed unit \cite{Nogueira2019TMB}. In this type of problem the material is itself a decision variable, and a record that cannot be assigned to one material is of little use.

In this context, the model's ability to capture the relevant variability and generalize within a given materials family tends to benefit from higher-fidelity inputs that are mechanistically correlated with ion transport (\textit{e.g.} local coordination environments, diffusion-channel topology, site connectivity, and lattice metrics) \cite{hargreaves2023database}. However, the fundamental, generalist databases that are able to provide such fundamental properties are usually disconnected from the key experimentally verified solid-state electrolyte values of ionic conductivity, diffusion, and other properties that are crucial for materials screening. On the other hand, the manual and expert-driven process required to collect and curate high-quality experimental data is complex and time-consuming, resulting in datasets that are typically very small by ML standards (often fewer than 10,000 entries) \cite{hargreaves2023database}, highlighting the necessity for new, densely-featured datasets that systematically link fundamental properties to experimentally measured transport parameters for a well-defined, labeled material structure \cite{therrien2025obelix}.

On the modeling side, domain knowledge can be embedded in the model when the data are scarce. Universal differential equations were trained with the experimental data of a batch crystallization \cite{Lima2023UDE}, and a neural network followed by symbolic regression was employed to correct the phenomenological model of an electric submersible pump \cite{Rebello2024interp}. Regarding molecular properties, viscosity--temperature correlations were introduced in the output layer of a graph neural network, evaluated on a curated dataset of 305 hydrocarbons \cite{Rebello2026expuffin}, and the domain-informed approach was also extended to a multimodal foundation model for small molecules \cite{Nogueira2026multipuffin}. All these models still require that each measured value belongs to a well-defined compound. For an SSE, this means a crystal structure, since the formula alone is not sufficient.

In this work, we address this gap by harmonizing three open-access datasets of experimentally reported solid-state electrolytes (OBELiX, LiIon, and Shon et al. (2023) \cite{shon2023extracting}) within a large-scale identification workflow that links experimental transport properties to standardized structural and theoretical descriptors from the Materials Project. Beyond resolving which specific material each record refers to, this linkage enables the systematic reuse of high-quality computed descriptors alongside experimentally measured performance. To explicitly capture uncertainty arising from polymorphism, doping, and inconsistent reporting, we introduce a tier system that quantifies the reliability of formula-to-structure assignments. The resulting resource supports both broad exploratory analyses and high-confidence subsets tailored to downstream tasks such as benchmarking, model development, and screening.

Finally, we develop and assess a retrieval-augmented generation (RAG) interface on top of the unified database to enable evidence-grounded, natural-language querying of the curated records. In RAG, the language model writes its answer from documents retrieved from an external index \cite{Lewis2020}. Large language models have been employed to extract structured records from materials science papers \cite{Dagdelen2024}, as well as to develop models and controllers for crystallization in multi-agent systems \cite{Lima2026agents}. When these models are used as operator agents in process control, it is possible to keep the decisions auditable if the conflicts between agents are resolved by deterministic rules, regardless of the language model output \cite{Nogueira2026LLM}. A similar division is adopted here: the numerical ranking is deterministic and the language model only writes the answer. The interface is designed to surface and summarize results directly from retrieved database entries, preserving traceability to specific records and sources. By using representative SSE queries, we show that this approach can efficiently retrieve chemically coherent subsets and produce numerically consistent summaries, while also exposing practical limitations such as the need to explicitly define project-specific labels (\textit{e.g.}, tier semantics) to avoid misinterpretation.

\section{Materials and Methods}
\subsection{Data Processing and Cleaning}

The methodology for constructing the harmonized solid-state electrolyte (SSE) database proceeds in two sequential stages: (i) the unification of heterogeneous experimental sources into a common schema, and (ii) the systematic cleaning and normalization of the resulting entries. A high-level overview of this pipeline is provided as pseudocode in Algorithm \ref{alg:harmonization}, serving as a concise reference for the detailed description that follows.

\begin{algorithm}
\caption{SSE Database Harmonization and Cleaning}
\label{alg:harmonization}

\tcp{Stage 1: Harmonization}
\ForEach{database $\in$ \{OBELiX, Liverpool\_Ionics, Shon\_2023\}}{
    \ForEach{entry in database}{
        Map entry to unified schema (Specific ID, Conductivity, DOI, Temperature, Space Group, CIF, ICSD Link)
    }
}

\tcp{Stage 2: Space Group Inference}
\ForEach{entry with missing space group}{
    \eIf{entry is amorphous}{
        Exclude from Materials Project matching
    }{
        Infer candidate space group(s) from family cluster
    }
}

\tcp{Stage 3: Formula Cleaning}
\ForEach{entry}{
    \If{formula is undefined or too generic}{Exclude entry}
}

\tcp{Stage 4: Conductivity Normalization}
\ForEach{remaining entry}{
    \If{conductivity is a range or has notation errors}{
        Parse and convert to single Float64 value via logarithmic average
    }
    Convert the reported unit to S cm$^{-1}$\par
    Flag values outside $10^{-20}$ to 1 S cm$^{-1}$
}
\end{algorithm}

The first step of the proposed methodology is to harmonize the experimental solid-state electrolyte (SSE) databases (\textit{i.e.} OBELiX \cite{therrien2025obelix}, the Liverpool Ionics Dataset \cite{durdy2023liverpool, hargreaves2023database} and the dataset from Shon et al. (2023) \cite{shon2023extracting}). This mapping step consisted of parsing the original tables (CSV/JSON) and, when required, extracting values from accompanying metadata fields so that all entries can be treated uniformly in downstream identification and matching. The three source datasets were used as publicly released by their authors, and Materials Project queries were performed through the \texttt{mp-api} client (database release v2025.09.25).
In order to preserve provenance, each raw entry is mapped onto a common schema composed of seven fields: (1) a source-specific identifier (``Specific ID'') to maintain traceability to the originating database, (2) ionic conductivity, (3) the DOI of the primary reference, (4) measurement temperature, (5) the reported space group when available, (6) the crystal structure file (CIF) or the minimal structural information required to generate it, and (7) any pre-existing link to a generalist identifier (ICSD), when the source database already provides one. The “Specific ID” was constructed using the format [XXX]–[Original ID], where [XXX] is a three-letter prefix denoting the source database (e.g., OBX, LIV, ACS) and [Original ID] is the identifier used in that database. For instance, the OBELiX entry with identifier ``\textit{ywe}'' was assigned the Specific ID ``OBX–ywe''. This convention ensures globally unique identifiers across merged datasets while preserving traceability to the originating source. All temperature values were standardized to °C. When temperature or structural descriptors were unavailable, the corresponding fields were recorded as missing values and addressed during subsequent cleaning and matching steps.

Given the frequent absence of a definitive space group in the experimental databases, \textit{i.e.} item (5) from the harmonized seven-property structure, other supplementary information such as family clusters (\textit{e.g.}, Garnet, Perovskite, NASICON) was taken into consideration to infer the most probable space group (SG) or a manageable subgroup of possibilities according to established crystallographic knowledge for each structural family. For instance, materials identified as belonging to the high-symmetry Garnet family were primarily assumed to possess the space group $Ia\bar{3}d (230)$, while the NASICON family allowed for a defined range of SGs, including $R\bar{3}c (167)$, $R\bar{3} (148)$, or $C2/c (15)$, which served as crucial filtering criteria in the subsequent matching phase. This structural inference was only applied to presumed crystalline materials; entries categorized as ``Glass'' or ``Glass-Ceramic,'' which are amorphous, were noted as not having a presence in the crystalline-focused Materials Project and were consequently excluded from the MP matching phase. The full set of assumptions regarding family clusters and their likely space groups is summarized in Table \ref{tab:family_clusters_sg}.

\begin{table}[htbp]
    \centering
    \caption{Overview of family clusters and their likely space groups (SG).}
    \label{tab:family_clusters_sg}
    \begin{tabular}{ll}
        \hline
        \textbf{Family Cluster} & \textbf{Likely SG} \\
        \hline
        Rocksalt          & Fm$\bar{3}$m (225) \\
        Anti-Perovskite   & Pm$\bar{3}$m (221); Pnma (62); P1 (1) \\
        Argyrodite        & F$\bar{4}$3m (216); Pna21 (33) \\
        LISICON           & Pmn21 (31); P1 (1); R$\bar{3}$ (148) \\
        Zircon            & I41/amd (141) \\
        Garnet            & Ia$\bar{3}$d (230) \\
        Thio-LISICON      & Pnma (62); Pmn21 (31); P21/m (11) \\
        Perovskite        & Pm$\bar{3}$m (221); Pnma (62); Amm2 (38) \\
        NASICON           & R$\bar{3}$c (167); R$\bar{3}$ (148); C2/c (15); P21/c (14); P1 (1) \\
        Glass             & Amorphous i.e. Not present in Materials Project\\
        Lysonite          & Not well established - Left Blank \\
        Olivine           & Pbnm (62) \\
        Phenakite         & R$\bar{3}$ (148) \\
        Glass-Ceramic     & Amorphous* i.e. Not present in Materials Project\\
        Other             & Not well established - Left Blank\\
        \hline
    \end{tabular}
\end{table}

The second stage of cleaning addressed internal inconsistencies and format errors within the raw data columns, with primary focus on the chemical formula and the conductivity values. Entries that lacked a proper chemical formula, such as those only named ``Polyethylene oxide'' or generalized names like ``NASICON,'' were classified as Underdefined Formulae and not considered; the same rule covers acronyms (\textit{e.g.}, LFP, LLZO) and oxidation-state notation (\textit{e.g.}, Cu(II)), which a permissive formula parser would otherwise coerce into unrelated compositions. This exclusion was critical because while a ``classic'' formula exists for NASICON ($\text{Na}_{1+x}\text{Zr}_2\text{Si}_x\text{P}_{3-x}\text{O}_{12}$), the term often refers to numerous doped variants in literature, and without further verification, automated matching is unreliable. Similarly, highly inconsistent reporting styles for conductivity values were identified and addressed. String-based values had to be programmatically converted to a unified numerical form (\textit{i.e.} \textit{Float64}). Simple notational errors, such as a leading dash in cases like $-10^{-10}$, were resolved by removing the dash and interpreting the value as $10^{-10}$. Entries reported with operators as strings (\textit{e.g.}, ``$1.0 \times 10^{-7}$'') were replaced by the numerical multiplicative operator and also converted to a \textit{Float64} type. The sources give conductivities in S cm$^{-1}$, mS cm$^{-1}$ or mS m$^{-1}$, and every value was converted to S cm$^{-1}$ according to its unit. For values representing ranges or averages (e.g., ``2.6 $\times 10^{-3}$ and 1.4 $\times 10^{-3}$'' or ``0.154 to 0.045''), the logarithmic average of the endpoints was computed to generate a single representative value. In cases where only a maximum bound was given (\textit{e.g.}, ``to $1.8 \times 10^{-4}$''), that value was adopted directly. Furthermore, noisy or garbled entries, such as ``$10^{-5}-1 \times 10^{-6}$'' (34 cases, listed in the repository), were checked manually and, where a range was recognizable, resolved by calculating the logarithmic average.

The Shon \textit{et al.} dataset was extracted from the battery literature by automated text mining, and a small number of outliers is inherent to a corpus of this size. To keep the statistics robust, values outside $10^{-20}$ to 1 S cm$^{-1}$ and seven entries with an ambiguous source text were flagged (212 entries, 6.8\% of the dataset). They are retained for full traceability, while the conductivity statistics and the query interface below use the other 2894 entries.

\begin{figure*}
    \centering
    \includegraphics[width=1\linewidth]{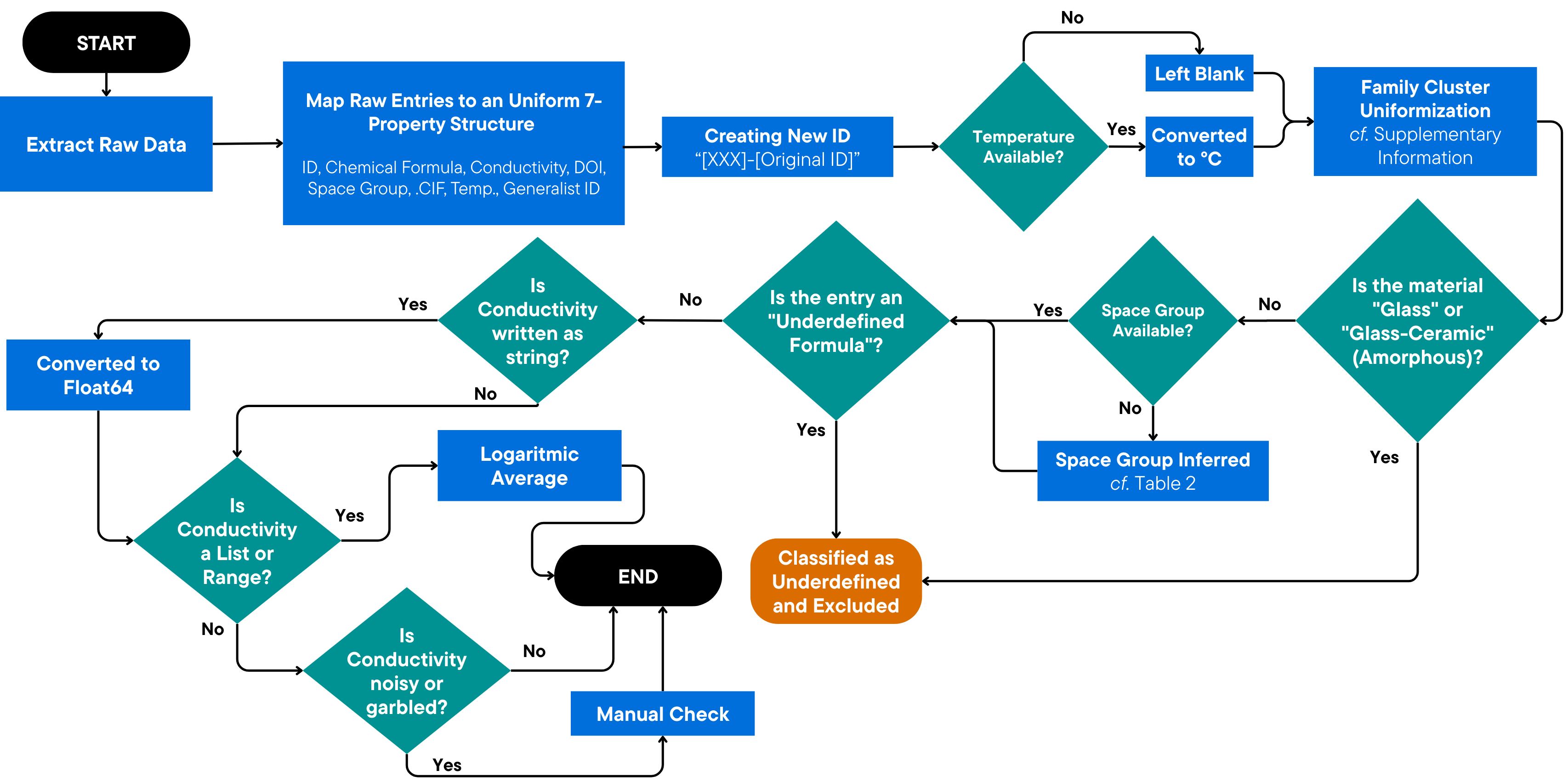}
    \caption{Flowchart of the technical cleaning and standardization process for the Solid-State Electrolyte (SSE) database.}
    \label{fig:datacleaning}
\end{figure*}

The goal of this multi-stage cleaning and normalization process, schematically summarized in Figure \ref{fig:datacleaning}, was to ensure that every remaining entry possessed a verifiable composition and a singular, standardized numerical value for ionic conductivity, making the data fit for high-throughput matching and predictive modeling.

\subsection{Matching Methodology and Tiers}

\begin{figure*}
    \centering
    \includegraphics[width=0.7\linewidth]{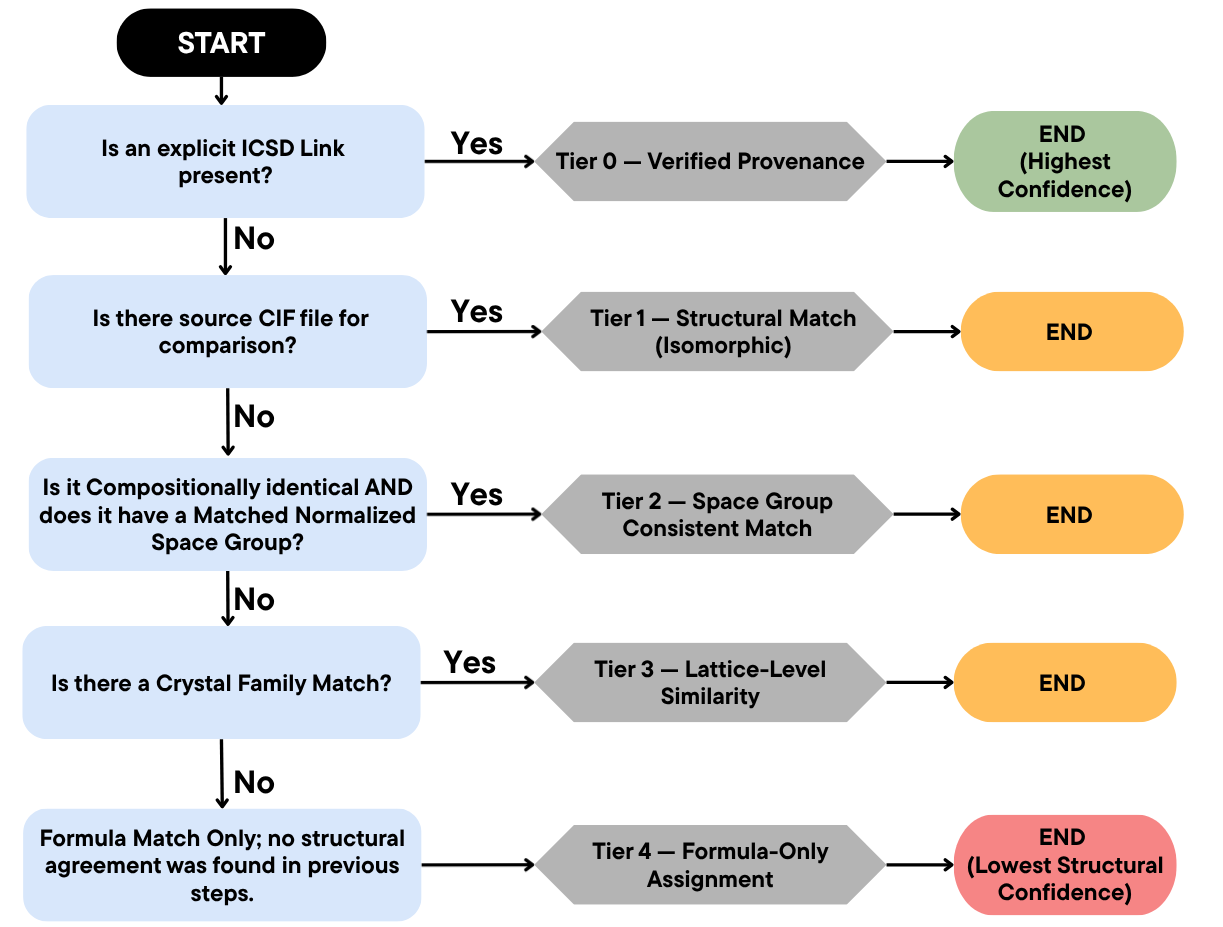}
    \caption{Hierarchical Matching Methodology and Confidence Tier Assignment.}
    \label{fig:hierarch}
\end{figure*}

To unify the cleaned experimental records with Materials Project (MP) entries, we define a hierarchical matching methodology composed of successive stages of increasing generality (Figure \ref{fig:hierarch}). The goal is not only to assign an MP identifier (MP-ID) to each experimental entry, but also to explicitly document which type of evidence supports that linkage. For this reason, each match is labeled with a \textit{Tier}, where tiers represent an evidence hierarchy based on the information used to establish correspondence: direct identifier provenance, structure-level agreement, or symmetry-constrained formula matching. Lower-numbered tiers correspond to stronger, more direct evidence (\textit{e.g.}, database cross-references or crystallographic equivalence), whereas higher-numbered tiers indicate matches supported by progressively weaker constraints and therefore higher ambiguity. This tier annotation enables downstream users to select subsets appropriate to their task - for example, prioritizing strict tiers for benchmarking and model training, or including broader tiers for exploratory screening and hypothesis generation. Tiers should therefore be interpreted as an evidence ranking rather than a guarantee of uniqueness, particularly for compositions with multiple polymorphs.

Tier~0 (Direct Identifier Provenance) attempts to establish an MP linkage using explicit, source-provided cross-references that can be resolved directly in MP, prior to any structure- or symmetry-based inference. When an ICSD accession number is available, the entry is queried using \texttt{MaterialsProjectAPI.by\_icsd}, and a Tier~0 match is assigned only if the ICSD value reported by the source record exactly coincides with a \texttt{database\_IDs.icsd} entry returned by MP, yielding a direct mapping to an MP material identifier (MP-ID). If this route does not yield an unambiguous linkage, the record proceeds to the structure- and symmetry-based stages (Tiers~1-4). In the experimental sources considered here, this identifier-based stage did not yield successful matches; it is included for completeness and generality of the methodology, and the effective linkage is therefore achieved by the subsequent tiers.

Tier~1 (Geometric Isomorphism) is applied to records that do not yield an unambiguous identifier-based linkage in Tier~0 but provide crystallographic structure information in the form of a CIF. This tier is evaluated after Tier~0 because structure matching necessarily relies on numerical tolerances (\textit{e.g.}, small variations in refined atomic positions, lattice parameters, or reported occupancies across sources), whereas identifier provenance provides a discrete and exact linkage when available. For Tier~1, candidate MP structures associated with the entry are retrieved using \texttt{MaterialsProjectAPI.structures\_for} and compared against the experimental CIF by converting both to \texttt{pymatgen.Structure} objects and evaluating geometric equivalence with \texttt{StructureMatcher}. Unless otherwise stated, we use $ltol=0.2$, $stol=0.3$, and $angle\_tol=5^{\circ}$, such that two structures are considered isomorphic when they match within these tolerances. When a match is found, the entry is assigned to Tier~1 and the corresponding CIF reference is retained as provenance, providing structure-level evidence of correspondence that is independent of space-group labeling.

The final stage performs \emph{formula-based matching with symmetry filtering} (Tiers~2--4) for records that do not yield an unambiguous identifier-based linkage (Tier~0) and for which structure-level comparison is not possible (Tier~1; \textit{e.g.}, missing CIF). Following the evidence-tier definition introduced above, these tiers assign MP candidates using progressively weaker constraints based on composition and symmetry. First, each composition is parsed into a \texttt{pymatgen.core.Composition} object and converted to a canonical reduced representation using \texttt{Composition(formula).reduced\_formula} \cite{ong2013python}. The reduced formula is then used to retrieve all compositionally identical MP candidates via \texttt{MaterialsProjectAPI.by\_formula}, generating a candidate pool that is subsequently filtered using symmetry information (including inferred space groups from Table~\ref{tab:family_clusters_sg} when applicable).

Tier~2 is assigned when the experimental entry and at least one MP candidate share the same space-group symbol after normalization (whitespace removal and hyphen standardization). This criterion applies a strict symmetry constraint beyond composition and therefore provides stronger match evidence than the subsequent tiers. If no exact space-group agreement is found, a broader symmetry constraint is applied at the crystal-system level. The crystal system (\textit{e.g}., triclinic, monoclinic, orthorhombic) is inferred from the space-group number using a standard lookup routine (\textit{e.g.}, \texttt{crystal\_system\_from\_number}). Tier~3 is assigned when the experimental entry and an MP candidate share the same crystal system, capturing cases where space-group reporting differs while remaining within the same lattice family.

Finally, entries that yield compositionally identical MP candidates (\textit{i.e.} same chemical formula) but for which the available symmetry information cannot be used to support the linkage (\textit{e.g.}, missing, inconsistent, or discordant even at the crystal-system level) are assigned Tier~4. This tier represents the least constrained linkage within the hierarchy and therefore the highest ambiguity among matches produced by the formula-based stage. If, after the stages above, several MP entries remain tied with identical match evidence, the tie is broken deterministically in favor of the smallest MP identifier; the full ranked candidate list is stored with every record so that any alternative rule can be applied without re-running the pipeline. This hierarchical methodology therefore combines identifier provenance, geometry-based validation, and symmetry-constrained compositional search to assign MP linkages with explicitly stated match evidence, enabling users to select subsets aligned with their tolerance for ambiguity in downstream analyses.

\section{Results and Discussion}
\subsection{Dataset Overview and Statistics}
This section summarizes the composition and coverage of the MP-linked corpus obtained by harmonizing OBELiX \cite{therrien2025obelix}, the Liverpool Ionics Dataset \cite{durdy2023liverpool, hargreaves2023database} and the dataset from Shon \textit{et al.} (2023) \cite{shon2023extracting} and applying the matching workflow described above. Each retained conductivity record is linked to an MP material identifier (MP-ID) and annotated with an evidence tier that encodes the strength of the formula-to-structure linkage, enabling users to select stricter or broader subsets depending on their tolerance for ambiguity.

The statistics reported below quantify dataset scope and expose where experimental coverage is dense, biased, or sparse across sources, structural families, conductivity ranges, and temperature metadata. These summaries provide practical guidance on what the current release can support - for instance, constructing higher-evidence subsets (T1--T3) for structure-resolved analyses and for downstream benchmarking or model development - and where limitations remain (\textit{e.g.}, underrepresented families, sparse per-material replication, and missing measurement metadata), which can constrain meta-analysis and temperature-dependent interpretation as discussed in the following sections.

\begin{figure*}
    \centering
    \begin{subfigure}[b]{0.9\linewidth}
        \centering
        \includegraphics[width=1\linewidth]{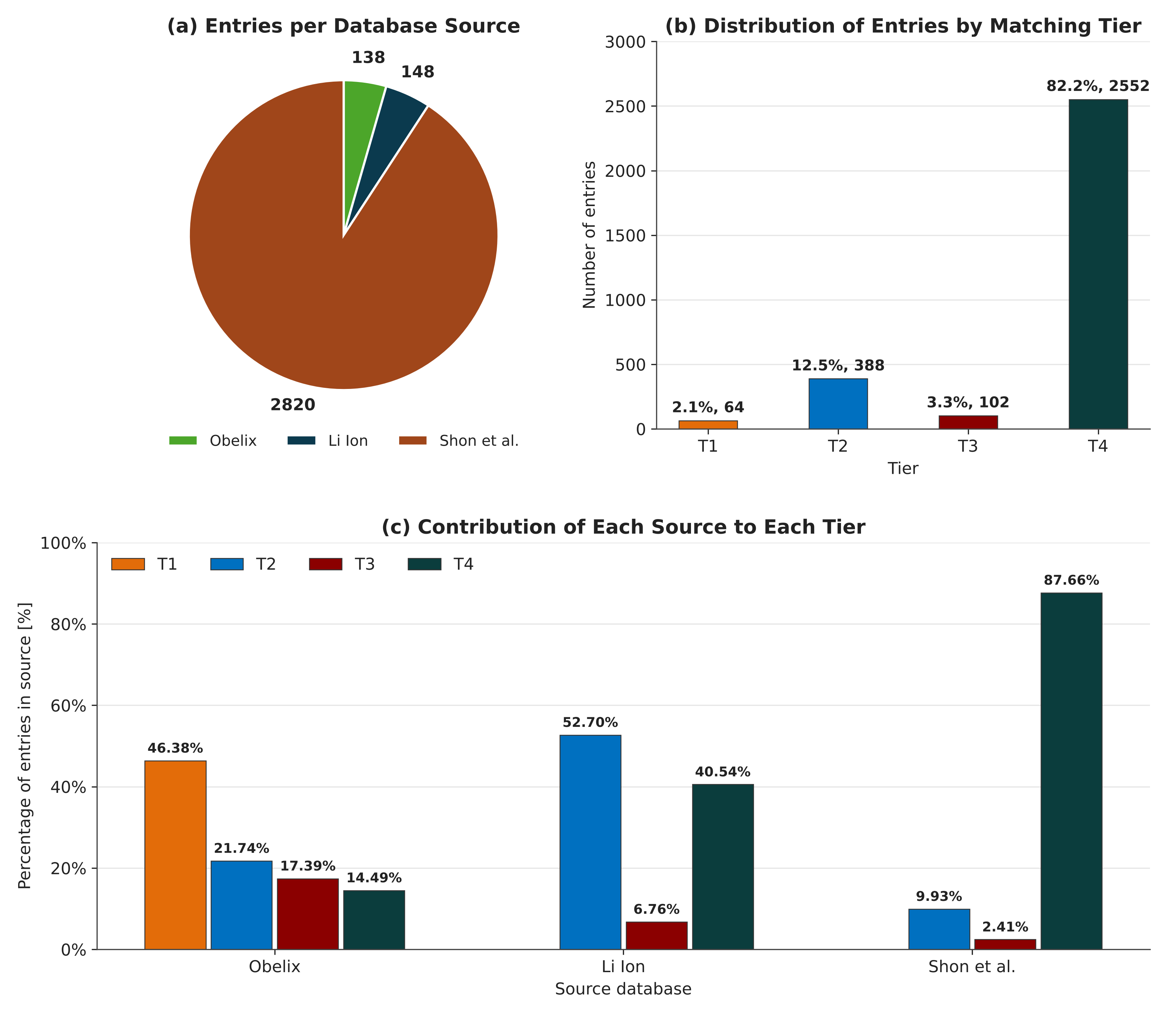}
    \end{subfigure}
    \caption{Entries by source database and matching tier. (a) Number of entries contributed by each source; (b) distribution of entries across matching tiers T1–T4; (c) tier composition within each source.}
    \label{fig:DataSources}
\end{figure*}

Figure \ref{fig:DataSources} summarizes the composition of the final MP-linked dataset after harmonizing the three experimental sources and applying the tiered matching workflow. Panel (a) reports the contribution of each source to the merged corpus, which is numerically dominated by the Shon \textit{et al.} dataset (2820 entries), with smaller contributions from OBELiX (138) and LiIon (148). This source imbalance largely reflects the original dataset sizes and motivates the explicit use of evidence tiers, which allow downstream analyses to separate a smaller, higher-evidence subset from the broader, more ambiguous portion of the merged corpus.

Panel (b) reports the global distribution of evidence tiers after linkage to Materials Project. Most entries fall into Tier~4 ($\sim$80\%), indicating that for the majority of reported conductivities the available metadata are insufficient to support a uniquely structure-validated MP linkage (\textit{i.e.}, the match is formula-based without symmetry- or geometry-level confirmation). Importantly, the tier annotation prevents this heterogeneity in match evidence from being collapsed into a single ``flat'' dataset. Instead, it separates a smaller, higher-evidence subset (T1--T3, 554 entries) from a broader, less constrained subset (T4, 2552 entries). Users can therefore select stricter or broader data slices depending on their tolerance for ambiguity in the structure assignment and the requirements of the downstream task.

Panel (c) explains why the global pattern looks this way by resolving tiers per source. OBELiX stands out as the most structurally reliable contributor: nearly half of its entries are Tier 1, and roughly 85\% fall in T1-T3. This reflects OBELiX's richer structural metadata (\textit{e.g.}, CIF-level information), and confirms that when experimental datasets report detailed structure, high-confidence MP linkage is achievable. LiIon plays an intermediate role, contributing mainly T2 and T4 entries, consistent with partial structural labeling. Shon \textit{et al.}, by contrast, provides the overwhelming share of total volume but is heavily skewed to T4 ($\sim$88\%), showing that large-scale text-mined conductivity datasets often lack the structural specificity needed for unambiguous database-level identity resolution. Even so, Shon \textit{et al.}'s scale still yields hundreds of high-confidence matches (T2-T3), making it a crucial source for chemical-space coverage.

Thus, Figure \ref{fig:DataSources} illustrates that structure-resolved linkage is achievable when experimental sources report sufficient structural metadata, while large literature-derived corpora typically concentrate in the least constrained tier. The resulting dataset therefore contains two practically distinct regimes: a smaller subset with stronger match evidence (T1--T3; 554 entries) and a larger subset linked primarily at the formula level (T4; 2552 entries; 3106 entries total), ultimately preserving coverage without collapsing entries of different evidence strength into a single undifferentiated corpus.

\begin{figure*}
    \centering
    \begin{subfigure}[b]{0.90\linewidth}
        \centering
        \includegraphics[width=1\linewidth]{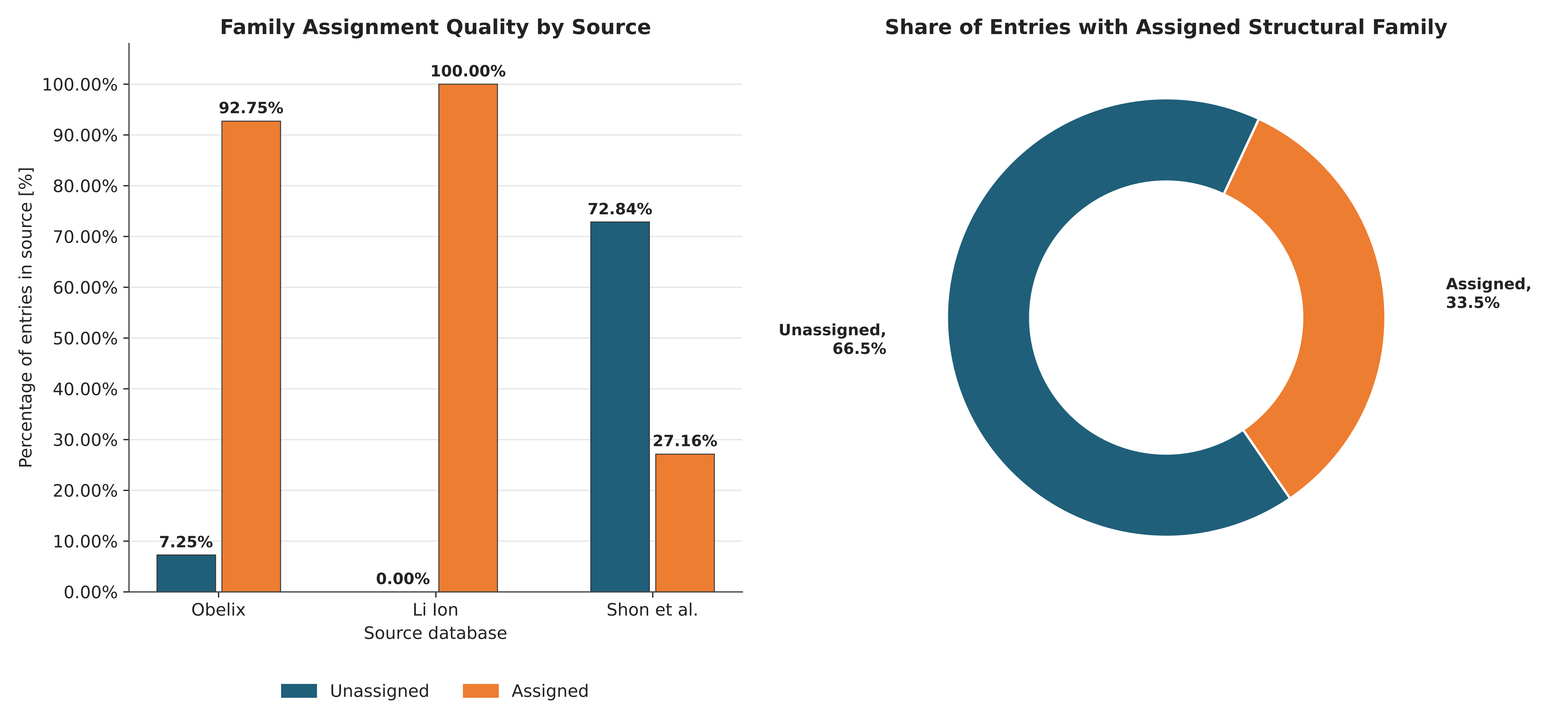}
    \end{subfigure}
    \caption{Family assignment coverage in the merged dataset. Left: fraction of entries with/without an assigned structural family for each source. Right: overall share of entries with assigned versus unassigned structural family.}
    \label{fig:QualityBySource}
\end{figure*}

Next, we examine the availability and consistency of higher-level structural labels, through the presentation of Figure \ref{fig:QualityBySource}.

Figure \ref{fig:QualityBySource} assesses structural-family labeling in the merged dataset. The left panel reports, for each source, the fraction of entries that arrive with an assigned structural family versus those that do not. OBELiX and LiIon exhibit very high assignment rates ($\sim$93\% and 100\% respectively), reflecting strong curation and consistent structural annotation practices. Shon \textit{et al.}, in contrast, shows substantially lower family coverage ($\sim$27\% assigned), indicating that large-scale text-mined or literature-aggregated datasets often omit structural-family labels even when conductivity values are present.

The right panel summarizes the consequence of source heterogeneity at the dataset level: roughly one third of entries in the merged dataset include a structural-family label, while about two thirds remain unassigned. This pattern primarily reflects differences in metadata completeness across the source datasets rather than an artifact introduced during harmonization. Since all records lacking a family label in the source were kept as \textit{Unassigned}, the figure therefore represents a practical limitation of the current SSE literature and its downstream datasets: conductivity values are frequently reported without standardized, machine-readable structural context. In turn, the scarcity of reliable structure labels remains a major bottleneck for systematic family-resolved analyses and for building unified experimental corpora at scale.

Importantly, Figure \ref{fig:QualityBySource} also reinforces the value of the MP-linkage workflow. Even though Shon \textit{et al.} contributes the bulk of entries, its lower labeling rate would have left most of those data points structurally ``anonymous'' in a conventional merge. By linking all retained entries to MP-IDs upstream, the present dataset ensures a unique structural anchor for every conductivity value, regardless of whether the original paper labeled a family. The result is a dataset that preserves broad experimental coverage while enabling structural or family-resolved analysis whenever labels exist - and motivating future work to expand such labels systematically.

Overall, the contrast between the three experimental databases indicates that comprehensive structural labeling is achievable in curated datasets, while the large fraction of unlabeled records in literature-derived collections reflects the broader, well-recognized challenge of standardized annotation and material identification in experimental materials data.

\begin{figure*}
    \centering
    \begin{subfigure}[b]{0.90\linewidth}
        \centering
        \includegraphics[width=1\linewidth]{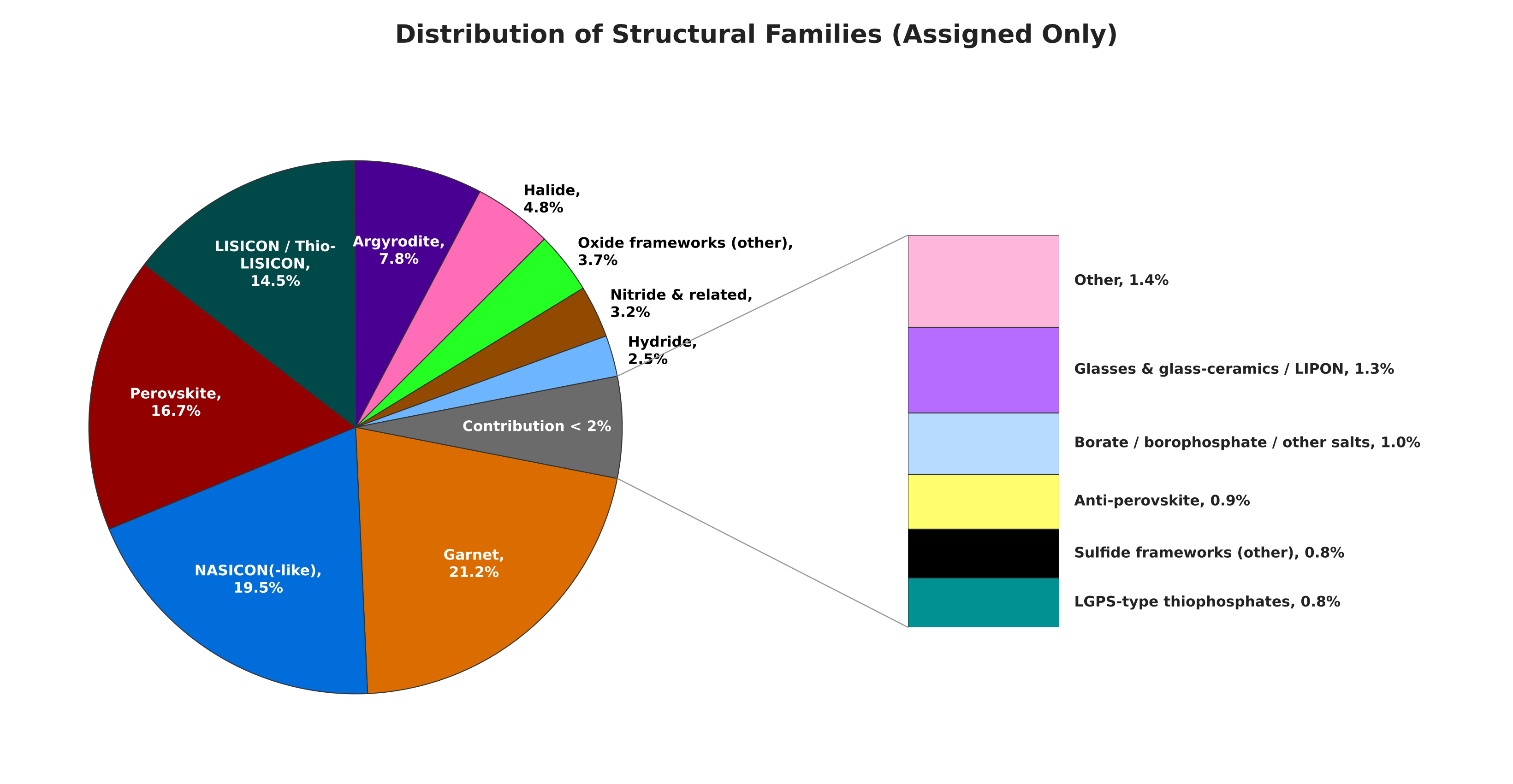}
    \end{subfigure}
    \caption{Distribution of structural families (assigned entries only). Pie chart showing the relative fraction of each structural family among entries with a structural family label.}
    \label{fig:EntriesPerFamily}
\end{figure*}

With that context in place, Figure \ref{fig:EntriesPerFamily} turns to the assigned subset and asks the next natural question: \textit{which structural families dominate the experimentally reported landscape once reliable labels exist?}

Figure \ref{fig:EntriesPerFamily} presents the structural-family composition of the assigned entries in the merged dataset. The distribution is strongly concentrated in a handful of well-known SSE families: Garnet ($\sim$21.2\%), NASICON-like (19.5\%), and Perovskite ($\sim$16.7\%) together account for more than half of the labeled entries. LISICON/Thio-LISICON ($\sim$14.5\%) and Argyrodite ($\sim$7.8\%) form the next tier of representation. The remaining families - halides, oxide frameworks (other), nitrides, hydrides, and several minor sulfide/borate/glass-ceramic categories - each contribute only a few percent or less. In this context, two takeaways should be highlighted:

First, the family spectrum aligns with the practical research focus of the SSE field. Rather than being skewed toward marginal or rarely studied chemistries, the assigned subset is dominated by structural archetypes that are repeatedly investigated as leading platforms for high ionic conductivity and practical deployment. This supports the interpretation that the merged dataset captures a representative cross-section of the contemporary inorganic SSE landscape.

Second, the presence of a long tail of less frequent families remains scientifically useful. Although their individual contributions are small, these categories reflect active exploratory directions (\textit{e.g.}, halides, glass-ceramics/LiPON-type systems, anti-perovskites, borate-based salts, and niche sulfide frameworks). Their inclusion broadens the structural and chemical diversity available for downstream analysis and model training, reducing the risk of conclusions that are overly dominated by a small number of flagship families.

A methodological clarification is also important for contextualizing subsequent figures: because Figure \ref{fig:EntriesPerFamily} considers only entries with assigned families, the reported proportions describe the distribution within the structurally characterized subset. This is appropriate for the analyses that follow, since conductivity- and temperature-dependent trends require reliable structural context. In parallel, the unassigned fraction quantified previously (Figure \ref{fig:QualityBySource}) delineates the boundary of what can be interpreted with high confidence.

Overall, Figure \ref{fig:EntriesPerFamily} establishes that the merged dataset is anchored in the dominant SSE families while retaining sufficient coverage of emerging or specialized chemistries to enable a structure-aware, generalizable way to perform statistical and machine-learning studies.

Next, we move the analysis beyond ``where the data came from'' and ``which structures they cover'', to the analysis of how those materials perform.

\begin{figure*}
    \centering
    \begin{subfigure}[b]{0.80\linewidth}
        \centering
        \includegraphics[width=1\linewidth]{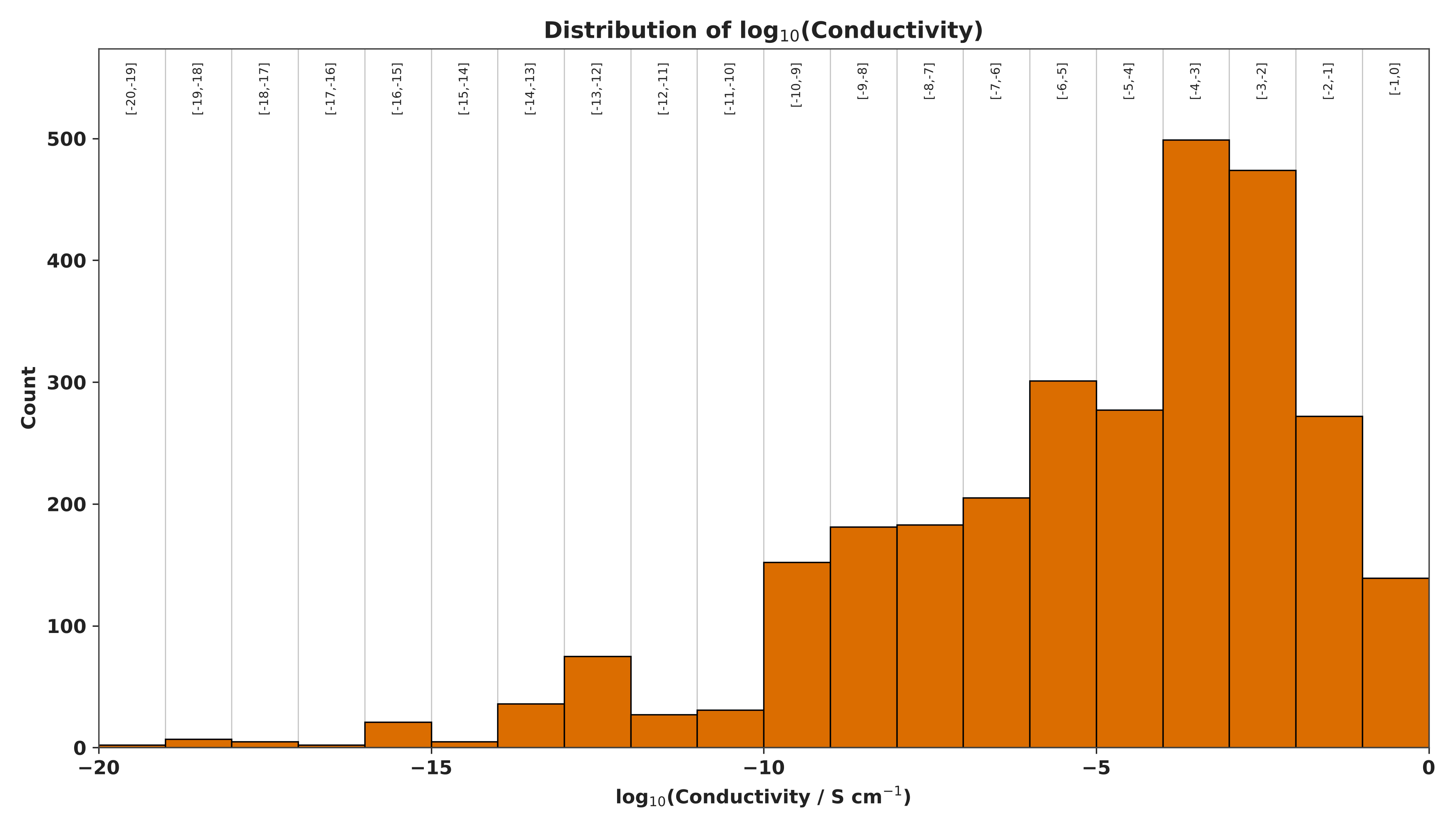}
    \end{subfigure}
    \hfill
    \begin{subfigure}[b]{0.8\linewidth}
        \centering
        \includegraphics[width=1\linewidth]{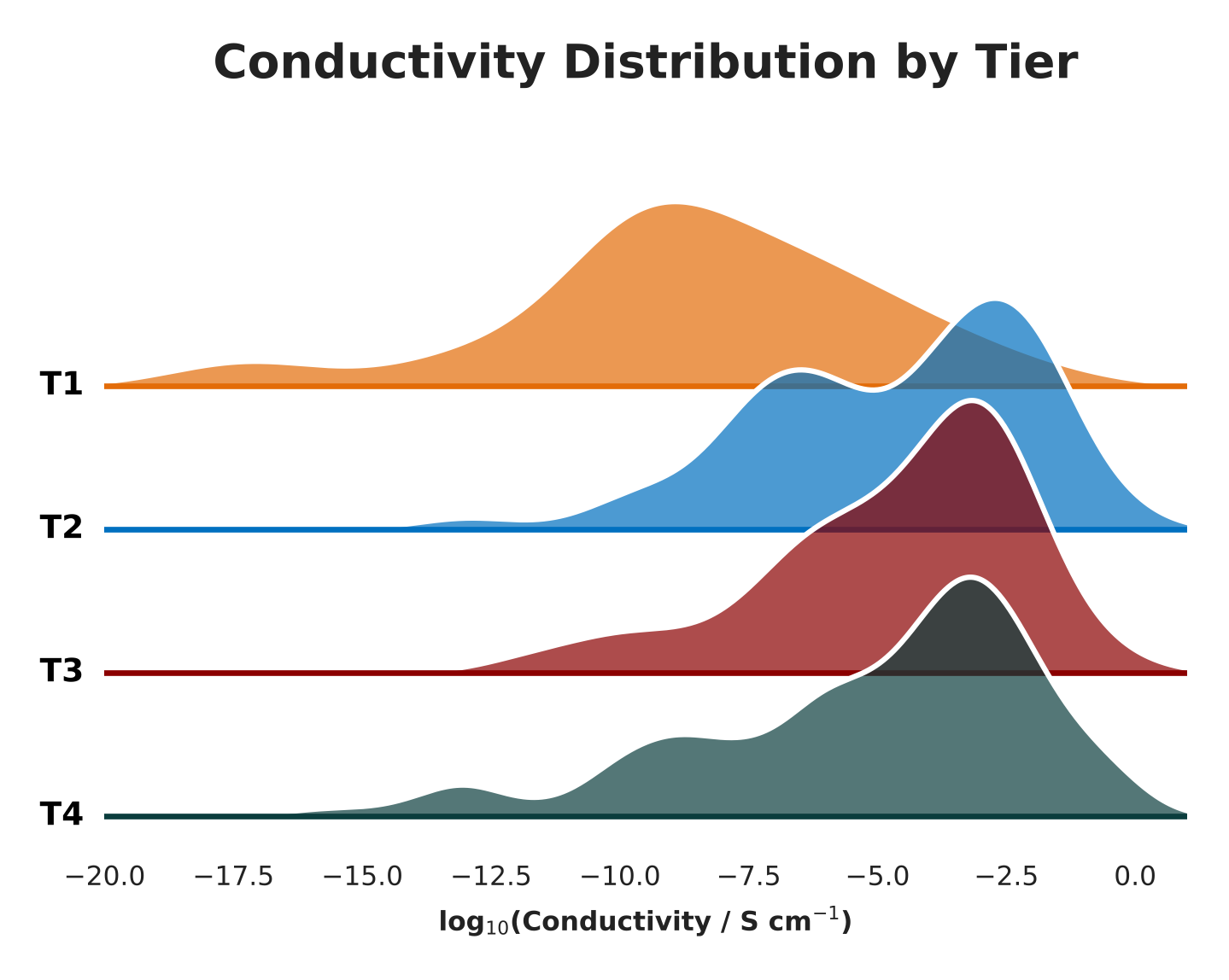}
    \end{subfigure}
    \caption{Conductivity distributions for all unflagged entries (93.2\% of the dataset) and by tier. Top: histogram of $\log_{10}(\sigma)$, where $\sigma$ is the ionic conductivity (S cm$^{-1}$). Bottom: ridgeline plots of $\log_{10}(\sigma)$ grouped by matching tier T1–T4.}
    \label{fig:ConductivityOverall}
\end{figure*}

Figure \ref{fig:ConductivityOverall} (top) reports the overall distribution of ionic conductivity on a logarithmic scale. The histogram spans nearly twenty orders of magnitude, from poorly conducting compositions below $10^{-15}$ S cm$^{-1}$ to rare cases approaching $10^{0}$ S cm$^{-1}$. The bulk of the data lie between roughly $10^{-10}$ and $10^{-1}$ S cm$^{-1}$, with a broad maximum between $10^{-4}$ and $10^{-2}$ S cm$^{-1}$. This pattern is consistent with the qualitative picture from the solid-electrolyte literature: the maximum coincides with the range of the established solid electrolytes, while truly ``superionic'' materials remain relatively scarce. The dataset draws on more than 1800 publications, and the medians of its three most frequently reported solid electrolytes, $1.0 \times 10^{-4}$ S cm$^{-1}$ for \ce{Li7La3Zr2O12}, $1.0 \times 10^{-2}$ S cm$^{-1}$ for \ce{Li10GeP2S12} and $2.2 \times 10^{-3}$ S cm$^{-1}$ for \ce{Li7P3S11}, fall within the range of the curated room-temperature values \cite{hargreaves2023database, therrien2025obelix}. It is therefore representative of the experimental record of the field. The figure also justifies the use of the log$_{10}$ as the primary target variable in subsequent analysis, since the dynamic range is dominated by multiplicative rather than additive variation.

Figure \ref{fig:ConductivityOverall} (bottom) decomposes the same conductivity distribution by matching tier. All four tiers overlap over ten orders of magnitude, and Tiers 2--4 populate nearly the same conductivity regime, with medians near $10^{-4}$ S cm$^{-1}$. Tier 4, which aggregates entries with the least stringent structure-ID matching, covers the widest range, reflecting its larger size and greater structural heterogeneity. Tier 1 also spreads over a wide interval, with more weight at lower conductivities. This follows from its criterion: the experimental structure itself has to match the fully ordered MP entry, whereas Tiers 2--4 link by composition and symmetry and thus include disordered structures, typically the better conductors. Two points follow from this behavior:

First, the tiering scheme is largely orthogonal to the transport property itself: tiers encode the strength of evidence supporting the structure assignment (identifier/structure/symmetry constraints), rather than partitioning entries by ionic conductivity. Consistent with this, the tier-resolved distributions in Figure \ref{fig:ConductivityOverall} show substantial overlap and no systematic shift toward higher or lower conductivity across T2--T4, while T1 reflects the fully ordered structures contained in MP. This is important for downstream use of the database, because it allows users to adjust the strictness of structural linkage (e.g., restricting to T1--T3 for more constrained structure-resolved analyses) without introducing a strong, unintended bias in the conductivity distribution.

Second, the presence of high-conductivity candidates in all tiers, including T2-T3, indicates that high structural fidelity and attractive transport properties can be obtained simultaneously; the database is not forced to trade data quality for performance outliers. Together, these results support the view that the unified dataset offers both a realistic picture of the SSE conductivity landscape and a controllable handle on structural reliability.

\begin{figure*}
    \centering
    \begin{subfigure}[b]{0.90\linewidth}
        \centering
        \includegraphics[width=1\linewidth]{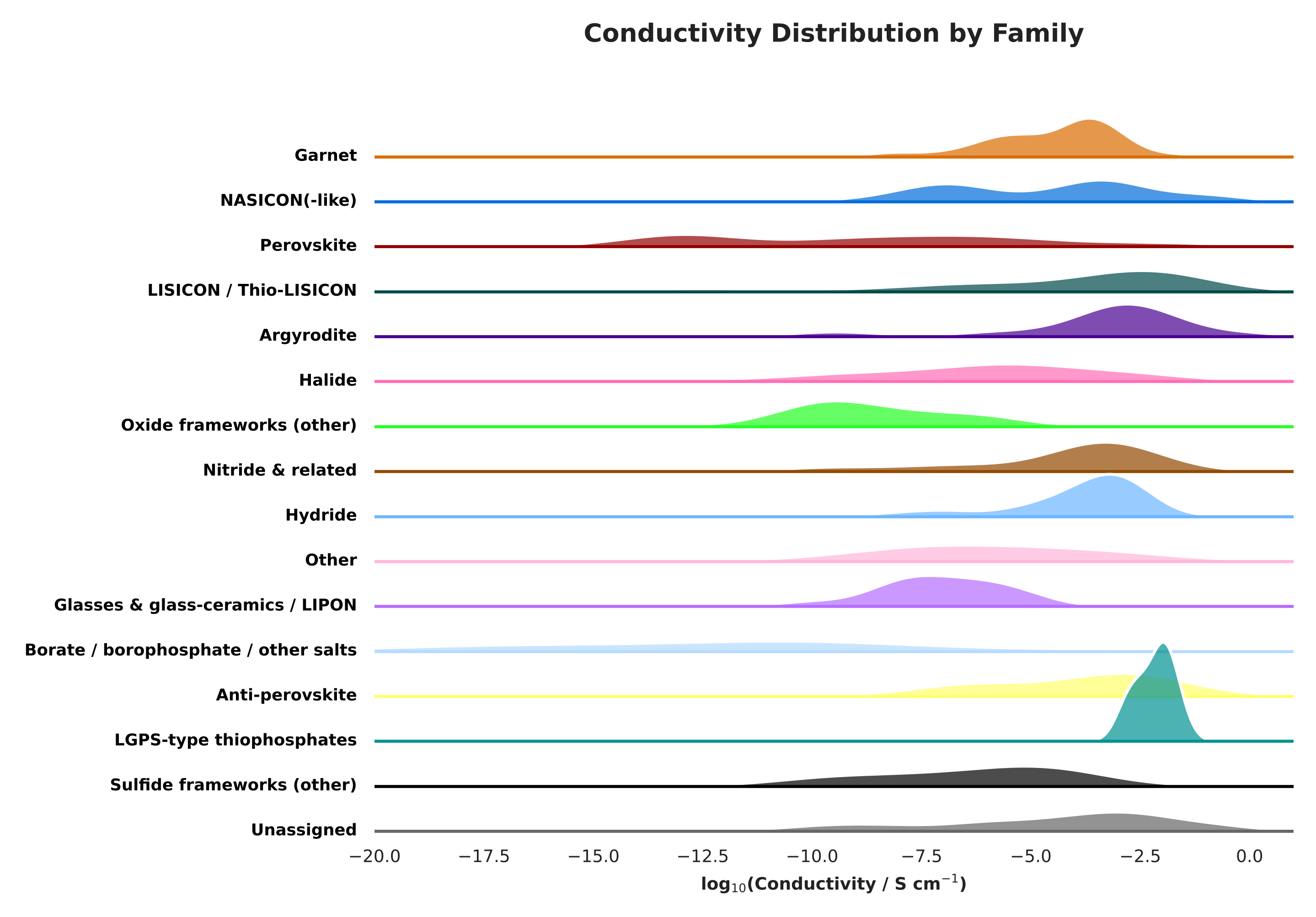}
    \end{subfigure}
    \caption{Conductivity distribution of all unflagged entries (93.2\% of the dataset) by structural family. Ridgeline plots of $\log_{10}(\sigma)$ for each structural family, including an “Unassigned” category.}
    \label{fig:Ridgeline}
\end{figure*}

Figure \ref{fig:Ridgeline} deepens this picture by resolving the conductivity landscape along structural families. Each ridge corresponds to the log$_{10}$ of the conductivity distribution of a given family, restricted to entries with an assigned family label.

The major oxide and sulfide families show distinct but physically reasonable profiles. Garnet and NASICON-like compounds exhibit relatively broad distributions centered in the mid-to-high conductivity regime, consistent with the view of these chemistries as workhorse oxide SSEs with significant tunability through composition and  doping. Perovskites also span several orders of magnitude, extending further toward lower conductivities, reflecting the coexistence of both well-optimized and poorly conducting variants in the literature, mostly of \ce{Li4Ti5O12}, which the Shon \textit{et al.} dataset lists under this structure type. In contrast, LISICON/Thio-LISICON, argyrodite, and especially LGPS-type thiophosphates are skewed toward higher conductivities, with the LGPS ridge appearing both narrow and shifted toward the most conductive part of the axis. This hierarchy closely mirrors the qualitative ranking typically reported in SSE reviews, where sulfide frameworks and optimized thiophosphates tend to outperform most oxides at comparable temperatures.

Several families with fewer data points - such as anti-perovskites or glass/LIPON - display narrower ridges, which should be interpreted primarily as an indication of limited sampling rather than intrinsically low variability. Nevertheless, their median values align with expectations: hydrides and anti-perovskites occupy relatively high-conductivity windows, whereas oxide frameworks (other), glasses and borate-based materials cluster at lower conductivity. The ``Unassigned'' group exhibits a broad, featureless distribution, reinforcing that structural family information is informative for stratifying transport behavior.

Overall, Figure \ref{fig:Ridgeline} shows that once conductivity is stratified by structural family, the dataset reproduces the qualitative performance trends that underpin current SSE design: sulfide-based frameworks concentrate the highest conductivities, oxide families provide a broad but generally lower-conductivity backbone, and more specialized chemistries occupy intermediate niches. This agreement between data-driven distributions and established chemical intuition indicates that the merged dataset can be used to study structure-property relations without introducing obvious artifacts in the conductivity hierarchy.

\begin{figure*}
    \centering
    \begin{subfigure}[b]{0.90\linewidth}
        \centering
        \includegraphics[width=1\linewidth]{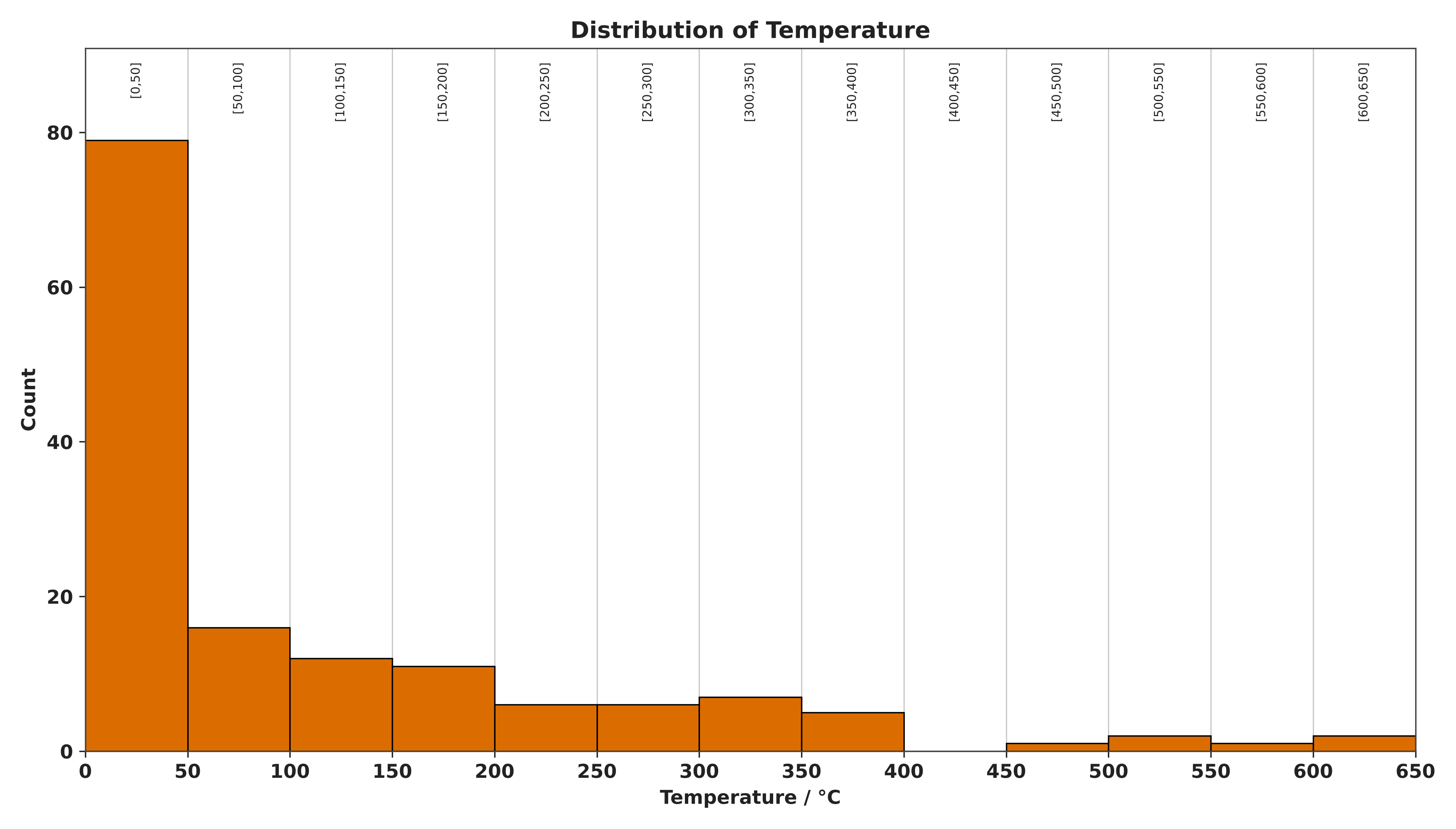}
    \end{subfigure}
    \caption{Temperature coverage of conductivity measurements. Histogram of reported measurement temperatures (°C) for entries with available temperature metadata.}
    \label{fig:TemperatureCoverage}
\end{figure*}

A natural question is then at which temperatures these ionic conductivities have been measured. Figure \ref{fig:TemperatureCoverage} summarizes the distribution of reported temperatures for the entries where this metadata is available. In absolute terms, only ca. 150 entries (5\%) include an explicit temperature. It is therefore important to highlight that the information reflects this subset rather than the full database. All temperature values present in the underlying source datasets were retained during curation, and the missing coverage therefore originates from the original literature and prior databases rather than from the harmonization procedure applied in this work.

The histogram shows a strong concentration of measurements in the 0-50°C interval, with progressively fewer data points at elevated temperatures and a long but sparsely populated tail extending to $\sim$600°C.

This pattern is fully consistent with the experimental focus of the field: most measurements target conditions close to room temperature or slightly above, where practical battery operation is expected. The moderate number of data points in intermediate windows (50-200°C) and the very limited coverage at higher temperatures indicate that truly systematic temperature sweeps are relatively rare. From a modeling perspective, this has two consequences. First, the database is well suited for benchmarking and training models aimed at predicting near-ambient ionic conductivity, which is arguably the most relevant design target. Second, the scarcity and uneven distribution of temperature metadata constrain the use of the present dataset for robust Arrhenius analyses or for learning detailed temperature-dependence laws; such tasks will require either complementary datasets or targeted follow-up experiments.

Importantly, by making this imbalance explicit, Figure \ref{fig:TemperatureCoverage} clarifies both the strengths and the limitations of the current temperature coverage rather than leaving them implicit in the raw data, establishing that temperature metadata is strongly concentrated near room temperature with a long, sparse high-temperature tail.

\begin{figure*}
    \centering
    \begin{subfigure}[b]{0.50\linewidth}
        \centering
        \includegraphics[width=1\linewidth]{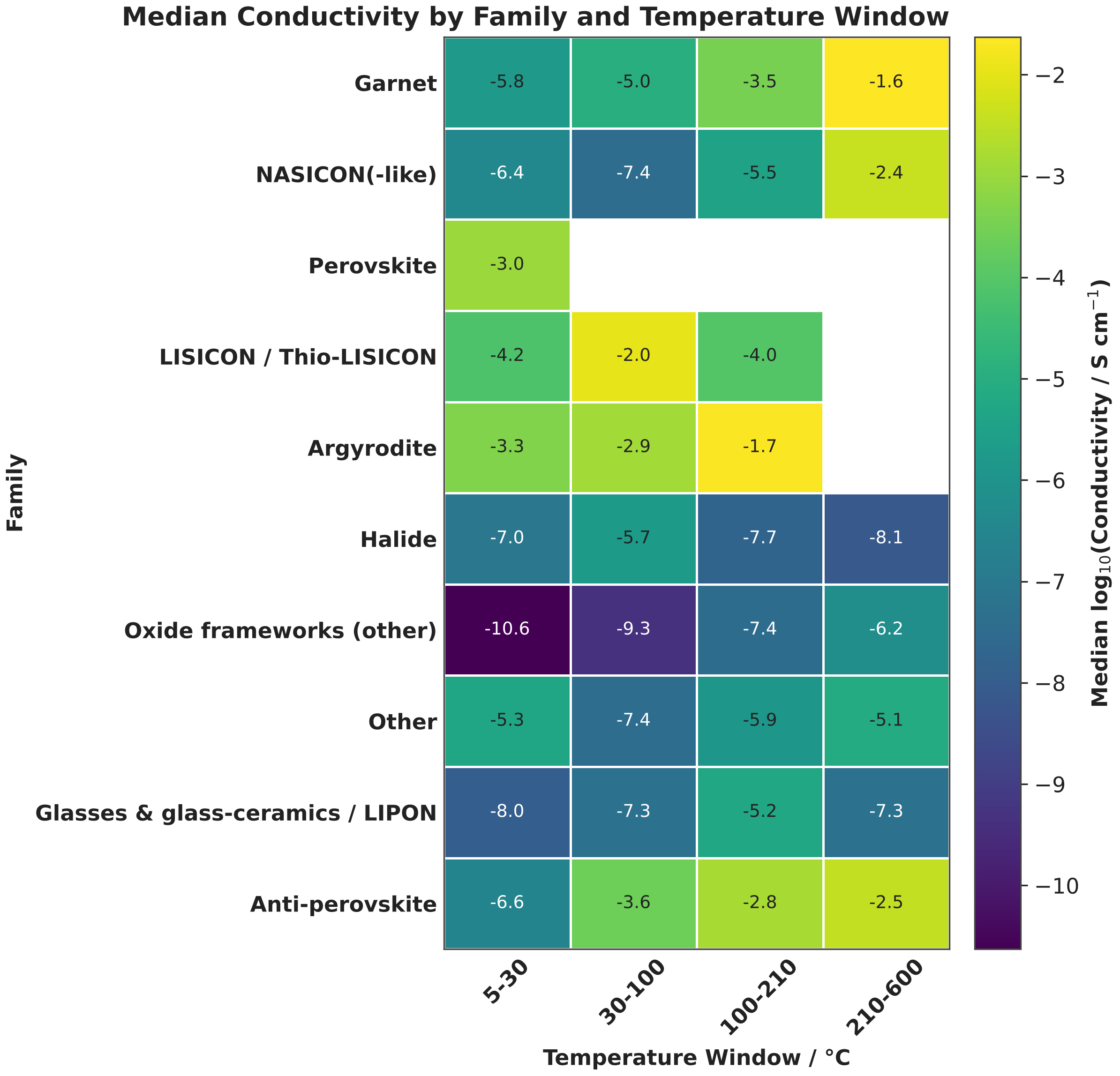}
    \end{subfigure}
    \hfill
    \begin{subfigure}[b]{0.40\linewidth}
        \centering
        \includegraphics[width=1\linewidth]{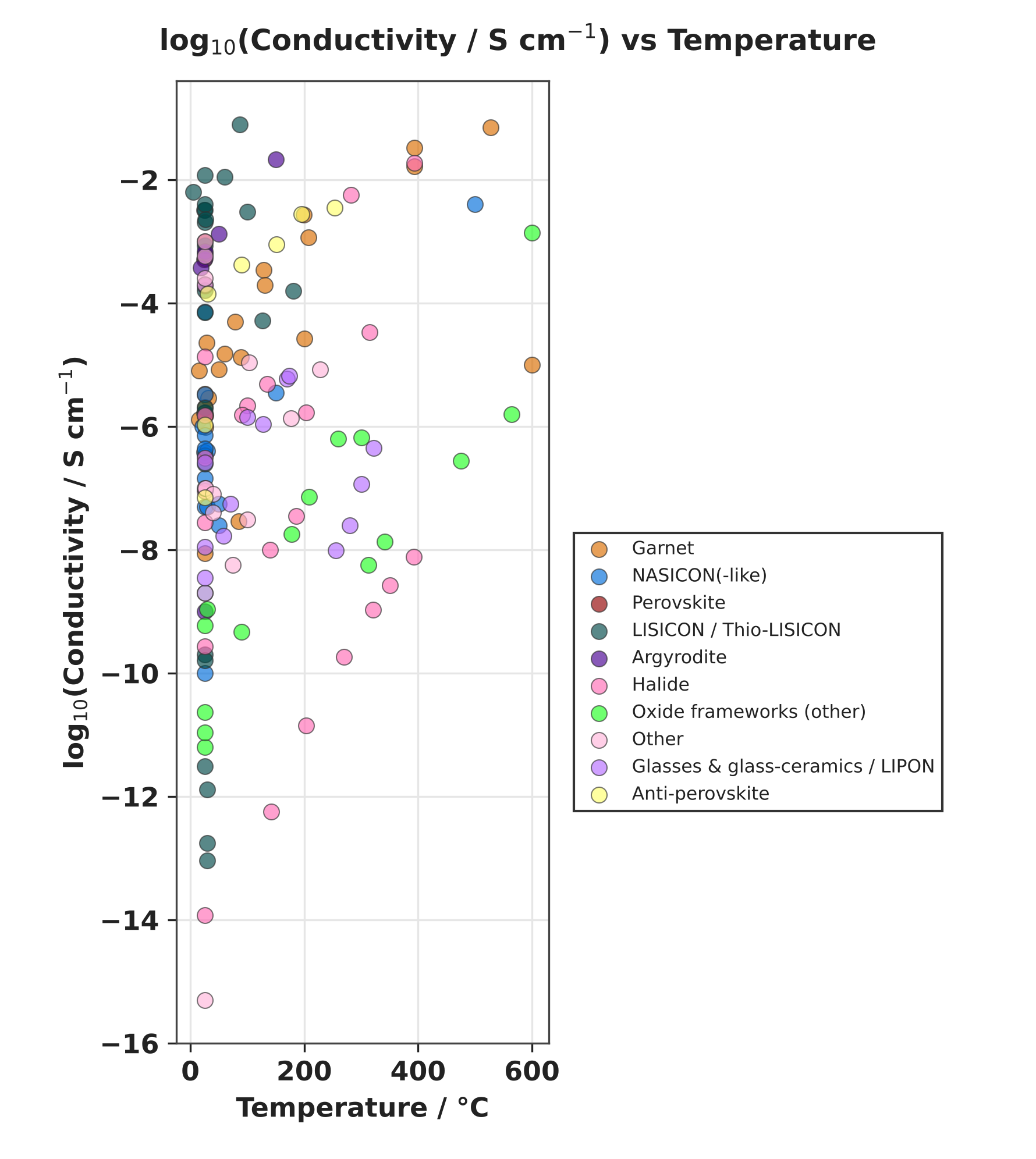}
    \end{subfigure}
    \caption{Temperature–conductivity landscape by family. Left: median $\log_{10}(\sigma)$ for each structural family in four temperature windows. Right: scatter plot of $\log_{10}(\sigma)$ versus temperature colored by structural family.}
    \label{fig:TemperatureFamilies}
\end{figure*}

To explore how temperature-dependent transport is represented across structural classes, we analyze the subset of entries for which both conductivity and measurement temperature are reported. Figure \ref{fig:TemperatureFamilies} combines this information in two complementary views: on the left, the median log$_{10}$ of conductivity for each structural family in four temperature windows; on the right, all individual datapoints as log$_{10}$ of conductivity vs. temperature, color-coded by family.

Across families with measurements spanning multiple windows (garnet, NASICON-like, LISICON/Thio-LISICON, argyrodite, anti-perovskite and other oxide frameworks group), the median conductivity generally increases with temperature, consistent with thermally activated ionic transport. Garnets, for instance, evolve from a median of $\sim 10^{-5.8}$ S cm$^{-1}$ in the 5-30°C window to $\sim 10^{-1.6}$ S cm$^{-1}$ at 210-600°C. NASICON-like and LISICON-type oxides show a similar overall trend, albeit with some non-monotonic behavior in intermediate windows that likely reflects small sample sizes and compositional diversity rather than a breakdown of Arrhenius behavior. At near-ambient conditions, the ranking of medians places perovskites, argyrodites and LISICON-type chemistries among the most conductive families, whereas halides, glasses/LIPON and generic oxide frameworks remain in the lower conductivity regime. This ordering is in agreement with established qualitative understanding of inorganic SSE design, and therefore provides an internal consistency check on the merged, MP-linked dataset and on the structural family assignments.

The scatter representation in Figure \ref{fig:TemperatureFamilies} further illustrates these trends at the level of individual measurements. Most datapoints cluster between 0 and 100°C, with sparse extensions up to $\sim$600°C for selected families, mirroring the temperature coverage discussed in Figure \ref{fig:TemperatureCoverage}. Within this range, higher temperatures generally coincide with higher reported conductivities for a given family, which is qualitatively consistent with thermally activated transport. However, the substantial vertical spread at fixed temperature, the family-dependent compositional diversity, and the limited number of measurements per temperature window mean that the present data are not suitable for extracting reliable activation energies or for detailed Arrhenius analysis. Instead, Figure \ref{fig:TemperatureFamilies} should be interpreted as (i) confirming that the merged dataset respects basic physical expectations regarding the sign of the temperature dependence, and (ii) identifying where temperature–family combinations are well represented versus clearly under-sampled.

\begin{figure*}
    \centering
    \begin{subfigure}[b]{0.90\linewidth}
        \centering
        \includegraphics[width=1\linewidth]{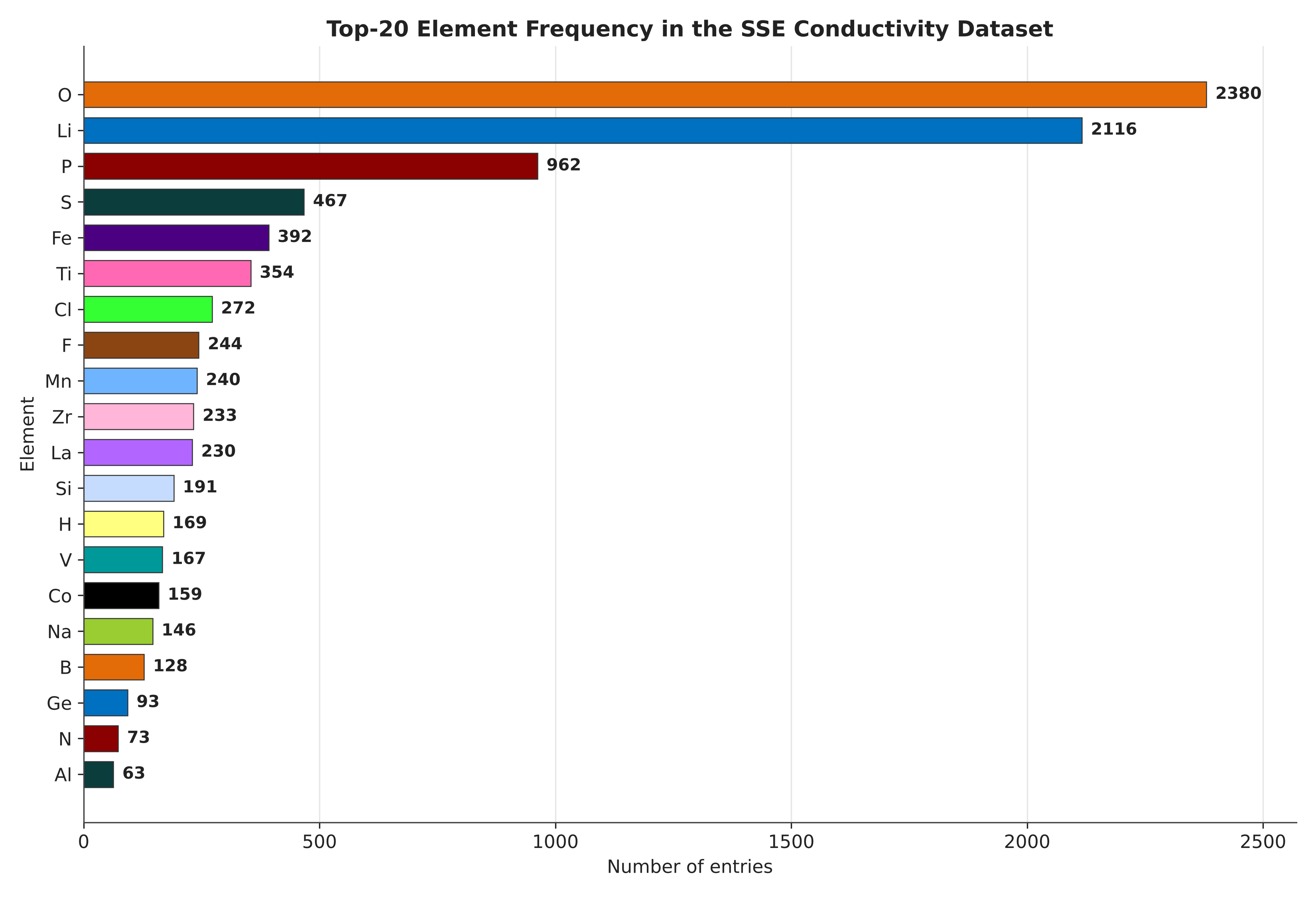}
    \end{subfigure}
    \caption{Elemental composition of the merged dataset. Horizontal bar chart of the 20 most frequent elements, counted over all entries.}
    \label{fig:ElementFrequency}
\end{figure*}

Figure \ref{fig:ElementFrequency} provides a compositional view of the merged dataset by reporting the frequency of the 20 most common elements across all entries. Oxygen and lithium clearly dominate, appearing in $\sim$2400 and $\sim$2100 entries, respectively, with phosphorus and sulfur following at a lower but still substantial level. The remainder of the top-20 is populated by transition metals (Fe, Ti, Mn, Zr, V, Co), network formers/modifiers (Si, B, La, Ge, Al), light elements (H, N) and halogens (Cl, F), each occurring in a few hundred to a few dozen entries.

This composition profile is consistent with the structural family distribution discussed in Figure \ref{fig:EntriesPerFamily}. The combination of Li, O, and P reflects the dominance of oxide and oxyphosphate frameworks such as garnets, NASICON-like phosphates, perovskites and LISICON-type materials. Sulfur, together with halogens like Cl and F, traces the presence of argyrodites, halide electrolytes and related thiophosphate chemistries. Zr and cations such as La, Ge, B and Al typically enter as framework cations, aliovalent dopants or framework stabilizers, mirroring common design strategies in the SSE literature (\textit{e.g.} Li-excess creation, sublattice disorder, glass-ceramic tuning), while Fe, Ti, Mn, V and Co stem mainly from electrode compounds such as \ce{LiFePO4} and \ce{Li4Ti5O12}, which the battery literature reports alongside the electrolytes. Overall, the elemental spectrum confirms that the dataset is concentrated on the same Li-O-P/S chemistries that underpin contemporary inorganic SSE research rather than drifting into exotic or poorly studied compositional space.

One detail worth clarifying concerns the NASICON-like family. While ``NASICON'' originally denotes Na$_{1+x}$Zr$_{2}$\allowbreak Si$_{x}$P$_{3-x}$O$_{12}$-type sodium superionic conductors, a substantial fraction of experimental reports refer to Li-substituted analogues as ``NASICON'' as well. In line with this prevalent usage, we retain the NASICON(-like) family label in the database while explicitly recording the actual stoichiometry, including Li-Na substitutions, at the composition level. This convention explains why Na appears far below Li in Figure \ref{fig:ElementFrequency}, despite the family's historical nomenclature, and highlights the practical, Li-centric focus of the current SSE development.

Also, it is important to note that Figure \ref{fig:ElementFrequency} reports entry counts, not unique compositions. Elements associated with chemistries that have been studied more extensively (\textit{e.g.} Li-La-Zr-O garnets) will naturally appear more often. For downstream machine-learning and screening applications, this bias is in fact desirable: it ensures that the densely sampled region of chemical space corresponds to technologically relevant hosts and dopant chemistries, while still leaving room to expand towards less explored elements in future iterations of the dataset.

\begin{figure*}
    \centering
    \begin{subfigure}[b]{0.70\linewidth}
        \centering
        \includegraphics[width=1\linewidth]{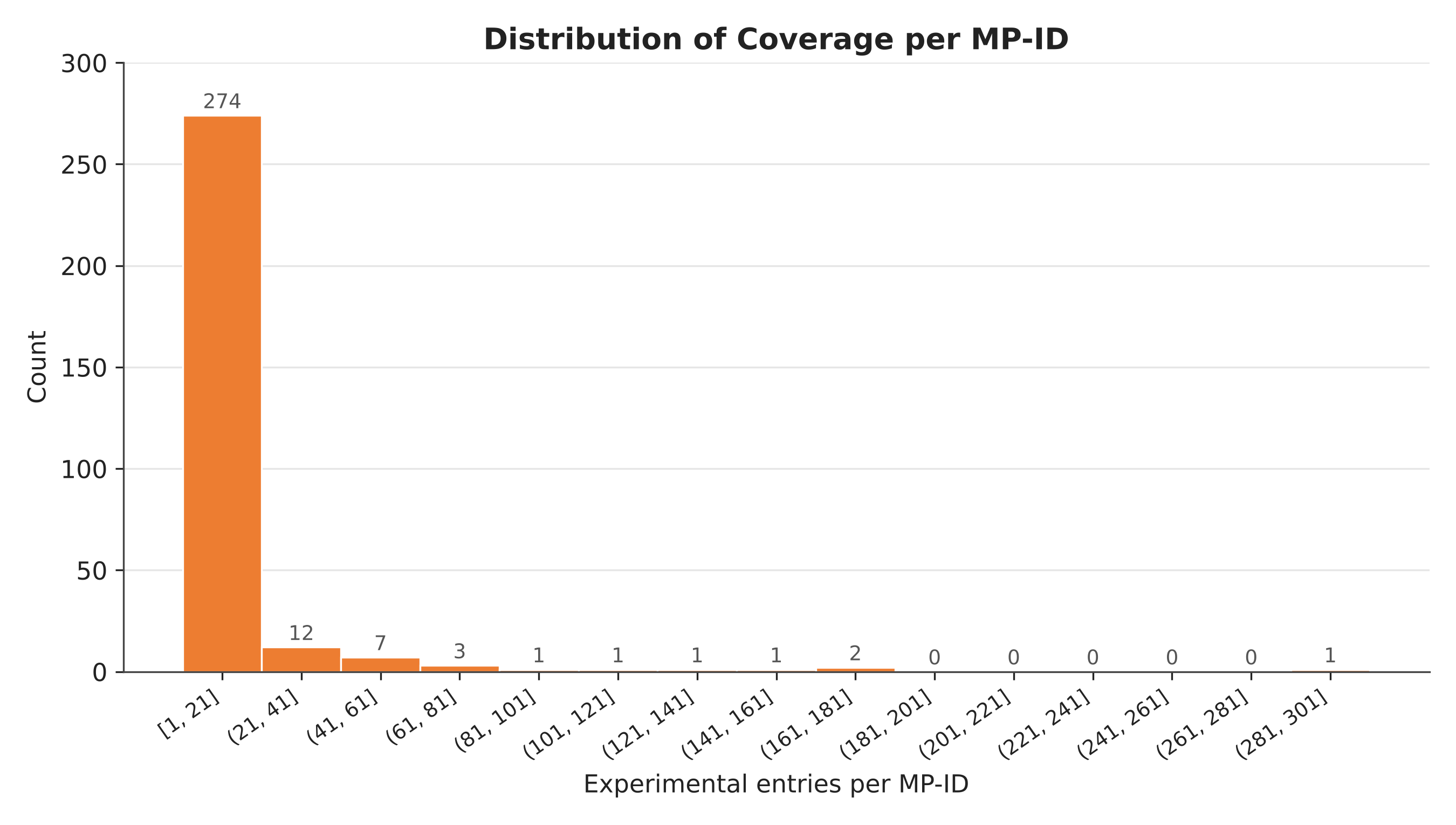}
    \end{subfigure}
    \hfill
    \begin{subfigure}[b]{0.70\linewidth}
        \centering
        \includegraphics[width=1\linewidth]{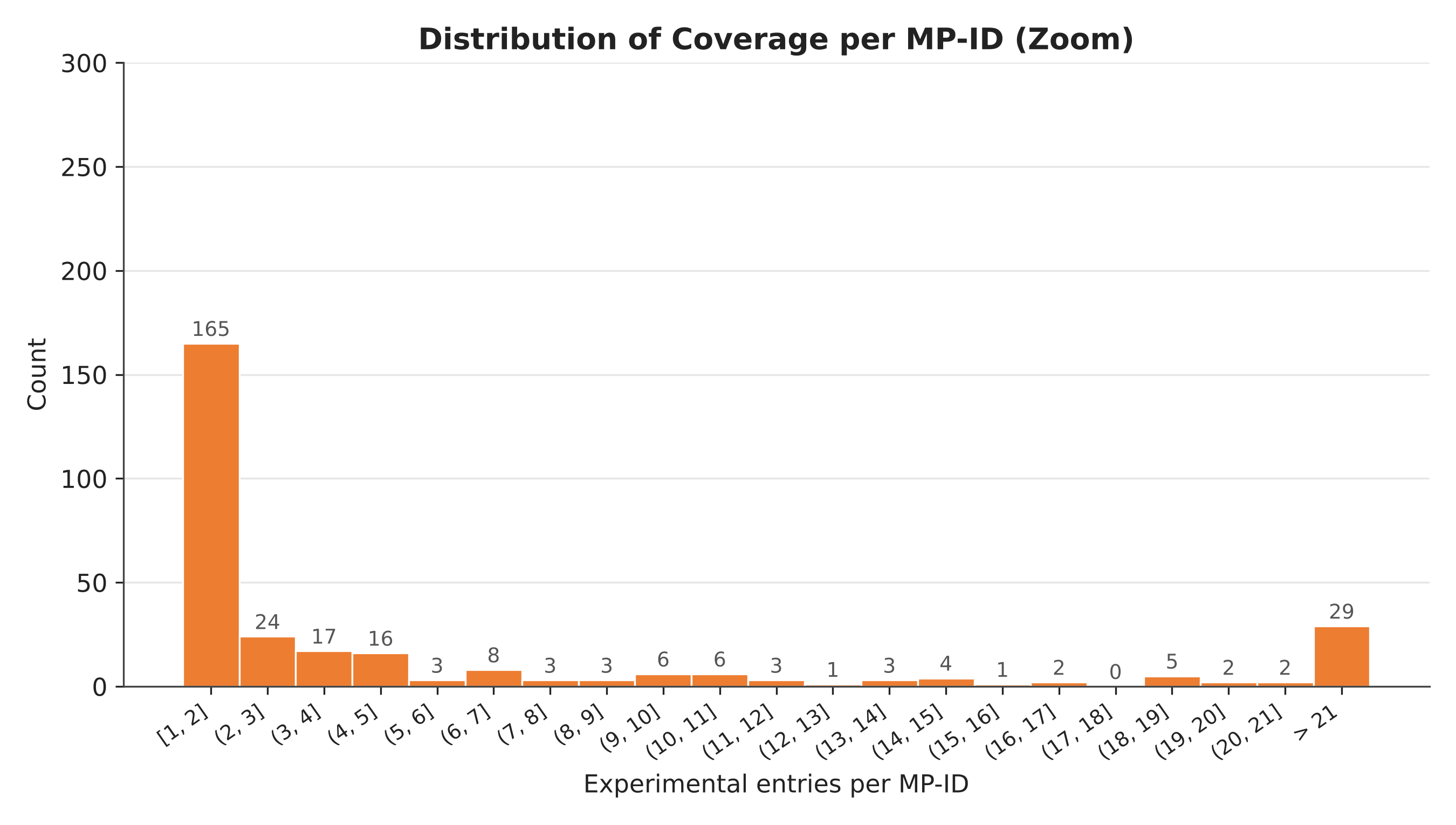}
    \end{subfigure}
    \caption{Experimental coverage per Materials Project entry. (a) Histogram of the number of experimental entries per MP-ID over the full 0–300 range. (b) Zoom of the same distribution for the 0–21 range.}
    \label{fig:EntriesPerMPID}
\end{figure*}

Finally, beyond which compositions and families are present and their distributions regarding conductivity and temperature, it is important to know how densely individual materials are characterized. Up to now, all the discussions were based on entry density. To close this section, the last analysis adopts an MP-ID-centric view, where Figure \ref{fig:EntriesPerMPID} shows the distribution of the number of experimental entries attached to each of the 303 distinct MP-IDs in the dataset. On top, the figure displays the full range (0-300 entries per MP-ID), while the bottom panel zooms into the 0-21 interval, where most of the data lie.

Both panels reveal a highly skewed coverage pattern. The vast majority of MP-IDs are represented by only a handful of measurements: most materials fall into the 1–2 and 3–4 entry bins, and only about one in five exceed 10 reported conductivities. A few outlier compositions accumulate from tens to almost three hundred measurements, which explains the long right tail visible in the top panel. In other words, the merged database is broad in terms of materials diversity (hundreds of distinct MP-IDs), but shallow in per-material sampling for most entries.

This imbalance has direct implications for how the dataset should be used. For ML or statistical modeling, these histograms make explicit that the resource primarily supports learning structure–property trends across many different materials, rather than building highly precise, per-material uncertainty estimates. At the same time, the small set of heavily studied MP-IDs forms a natural “benchmark subset” for validating models, probing reproducibility across experiments, or analyzing systematic effects such as dopant level or processing conditions. Crucially, the linkage transforms a heterogeneous literature corpus into an object where experimental coverage per material is transparently quantifiable.

Taken together, Figures \ref{fig:DataSources}-\ref{fig:EntriesPerMPID} show that the merged SSE-MP dataset is both extensive and deliberately structured. It aggregates over 3000 conductivity measurements from three complementary sources, assigns them to well-defined confidence tiers, and anchors them to MP entries with rich structural and computational descriptors. The data span the main inorganic SSE families and chemistries used in practice, cover nearly twenty orders of magnitude in ionic conductivity, and include temperature metadata for a subset of entries that is sufficient to reveal consistent thermal trends while also exposing gaps in the experimental record. At the same time, the analysis highlights the real biases of the field - dominance of a few canonical families and chemistries, sparse per-material coverage, and uneven temperature reporting. This combination of breadth, explicit match quality, and quantified limitations is what makes the dataset a useful understructure for model development and machine-learning applications.

\subsection{Database Implementation into an AI-assisted Structure}
\begin{figure*}
    \centering
    \includegraphics[width=1\linewidth]{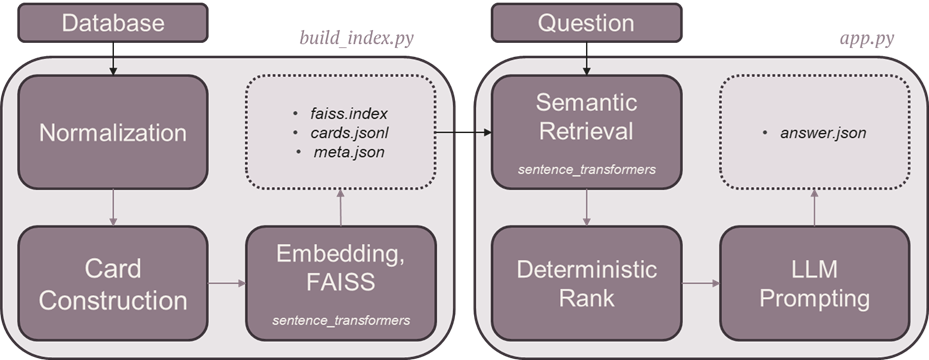}
    \caption{Graphical abstract of the methodology of this Case Study. The database information is normalized, transformed into cards and embedded using \textit{sentence transformers}. For each question, the three persistent artifacts are read to perform the semantic retrieval, apply a deterministic conductivity-based ranking on the subset, and feed the ranked records into a constrained LLM prompt that returns a grounded natural-language answer and a structured JSON output.}
    \label{fig:CaseStudyGraphicalAbstract}
\end{figure*}

This case study introduces a retrieval-augmented generation (RAG) interface. This interface enables users to access curated conductivity records in natural language, with evidence always supported by direct references (provenance) to exact database entries. The methodology includes three stages: (i) converting each database record into a uniform textual form suitable for information retrieval, (ii) building a vector index over dense embeddings of each record, and retrieving the most relevant entries for a given user query, and (iii) generating grounded answers conditioned on retrieved context, using a local (on-premise) and offline Large Language Model (LLM). All results can be traced back to the source database entries. The following subsections describe how each stage was implemented. Figure \ref{fig:CaseStudyGraphicalAbstract} gives a visual summary.

We evaluate the interface using sample queries about SSEs to highlight its strengths and limitations for this dataset. More specifically, question 1 (Q1) aims to evaluate the ability to answer the top-conductivity question given a family-type constraint, in Section \ref{sec:q1}; question 2 (Q2) tests the ability to identify and analyze the conductivity variance and data quality tiers of a given garnet electrolyte, in Section \ref{sec:q2}; question 3 (Q3) assesses the reliability and hallucination resistance when tasked with edge cases, such as missing data, in Section \ref{sec:q3}.

\subsubsection{Methodology}
\paragraph{Documents Generation and Embedding}

To enable semantic querying over the matched conductivity database, we serialized each unflagged row of the curated dataset into a self-contained textual document. Each document consists of standardized column names paired with their corresponding values, with missing or undefined entries represented by the literal token \textit{nan}. To avoid exceeding a practical context length, documents longer than 4000 characters were truncated with an appended ellipsis. A canonical identifier (ID) was assigned to each entry to enable traceability back to the source database.

Finally, each document was embedded using the \textit{Sentence Transformers} \textit{all-MiniLM-L6-v2} encoder \cite{reimers2019sentence}\footnote{\url{https://huggingface.co/sentence-transformers/all-MiniLM-L6-v2}}, mapping documents to a 384-dimensional dense representation. Embeddings were L2-normalized (unit length) to make cosine similarity equivalent to inner product. The resulting matrix of shape $N \times 384$ was converted to 32-bit floating-point before indexing.

For similarity search, we employed FAISS \cite{johnson2019billion, douze2024faiss} with an exact inner-product index (IndexFlatIP), using the embedding size as the index dimensionality. Given the modest dataset size, the exact k-nearest-neighbor search provides deterministic, fast retrieval without the approximation errors introduced by more complex indexing schemes (\textit{e.g.} product quantization or HNSW).

\begin{figure*}
    \centering
    \includegraphics[width=1\linewidth]{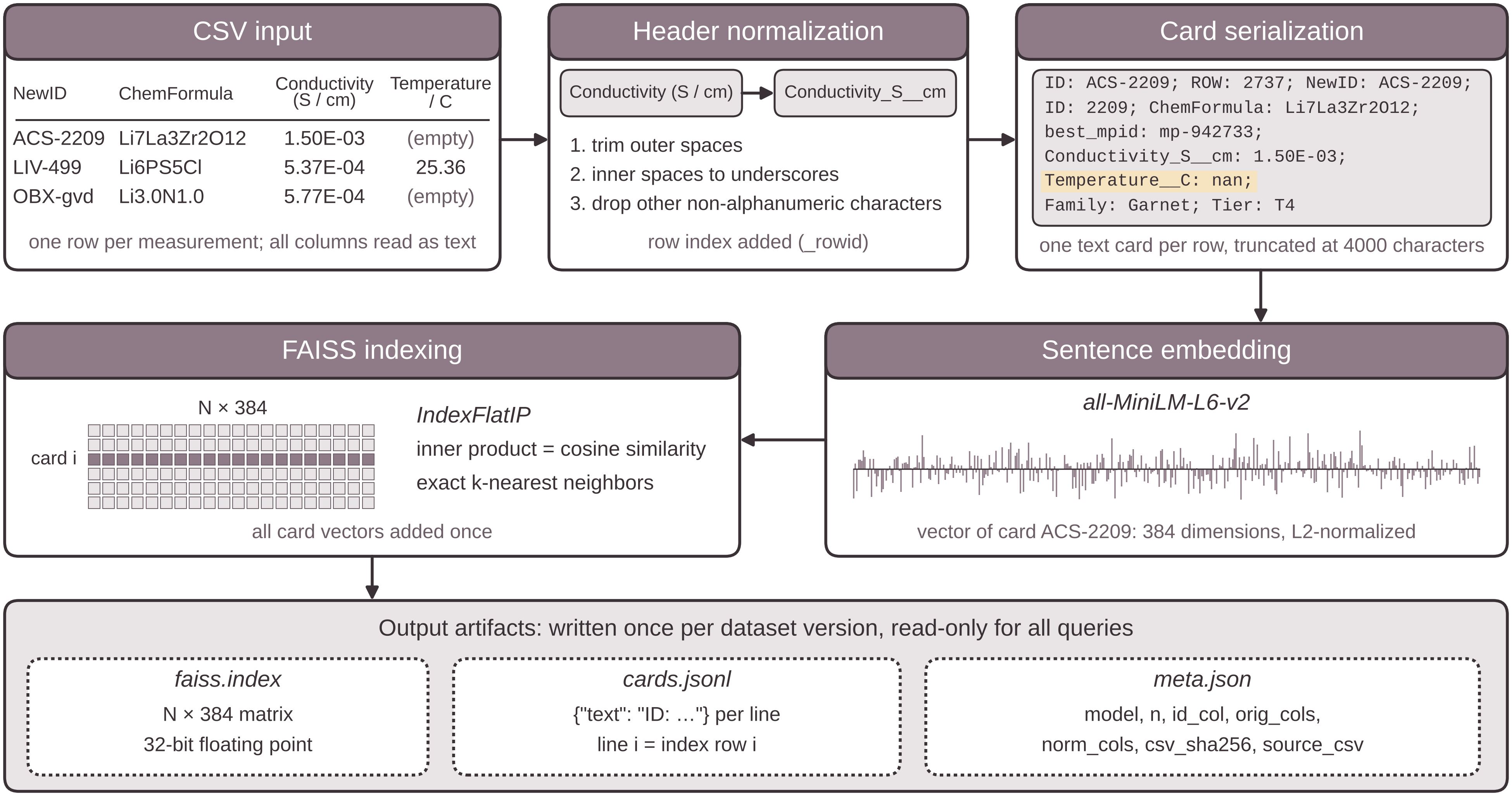}
    \caption{Graphical abstract of the document generation and embedding. Database rows are normalized and serialized into text cards. They are further embedded through all-MiniLM-L6-v2, and indexed via FAISS IndexFlatIP, producing three immutable output artifacts used in all subsequent queries.}
    \label{fig:CardsCreation}
\end{figure*}

The embedding pipeline produces three persistent artifacts: the FAISS index, the serialized passages, and a metadata record capturing provenance information (model name, column mappings, and a cryptographic hash of the source file). These artifacts are immutable and produced once per dataset version. All subsequent queries operate exclusively on them, ensuring reproducibility across a fixed version of the underlying database.  This system is graphically represented in Figure \ref{fig:CardsCreation}.

\paragraph{Retrieval-augmented query interface}

The previously described text-vector index is queried via a lightweight retrieval-augmented interface. This interface takes a free-text question and retrieves a semantically relevant subset of database entries. It then applies a deterministic numerical ranking over that subset. Finally, it uses a local LLM to produce a short answer grounded in real experimental data.

The retrieval uses two key hyperparameters: the number of retrieved neighbors \textit{k} and the number of top-ranked records \textit{top\textunderscore n}. Typical values in this case study are $k \in [60, 100]$  and $top$\textunderscore n $\in [5,30]$, as detailed in the Supplementary Information.

For semantic retrieval, each incoming question is embedded into the same vector space used during index construction through the Sentence Transformers. The resulting 384-dimensional vector is L2-normalized and then passed to FAISS. FAISS performs an exact k-nearest-neighbor search under inner product (cosine) similarity. The service requests the top-k indices and maps them back to the corresponding text documents. This is the only semantic step in the pipeline. All further processing uses explicit fields from these retrieved cards.

To answer conductivity-focused questions, the interface does not delegate any numeric reasoning to the language model. Instead, it uses a deterministic post-retrieval ranking of the retrieved subset. Simple regular-expression matchers extract fields of interest from each document. Documents are sorted by conductivity in descending order, and the top-N results are presented to the language model. This deterministic ranking ensures the Top Records set is reproducible.

If the retrieval step yields no document with a valid conductivity field, the system enters a fallback mode. For example, this occurs when a query has a property that is not present in the database. The system skips numeric ranking entirely and instructs the model to answer, if possible, using only the raw text in the retrieved documents. If the requested information is not available, the model reports it.

The final step is to generate a human-readable answer constrained to the selected documents. We used Llama3.1:8b \cite{grattafiori2024llama3} as the LLM, with \textit{temperature = 0.0} to minimize stochastic variation.

The prompt is constructed in two parts. First, a structured context block enumerates the top-N entries. This includes their identifiers, chemical formulas, conductivities, temperatures, data quality tiers, and structural families. Second, an instruction block directs the model to list the entries in descending order of conductivity. The model then provides a brief scientific commentary (typically two to three sentences) on observed trends, such as which structural families dominate the highest conductivities.

In fallback mode, a different prompt template is used: the model is given a small batch of retrieved documents without any ranking and is instructed either to summarize what the database contains about the user's query or to explicitly state that no relevant data was found.

\subsubsection{Results and Discussion}
This section evaluates the behavior of the retrieval-augmented interface when applied to the curated conductivity database, focusing on whether the language model produces responses that remain numerically consistent with the retrieved records and scientifically meaningful in the SSE context. Using a small set of representative domain queries, we assess the practical utility of this semantic query layer for interactive exploration of the matched dataset and document its prospects and limitations for interpreting database-specific fields and evidence-tier annotations.

To this end, we analyze three aspects of the queries: (i) the subset of entries retrieved by semantic similarity, (ii) the deterministically ranked ``Top Records'' derived from this subset, and (iii) the natural-language answer produced by the local language model. The retrieved and ranked records are directly compared with the underlying CSV, so that numerical correctness and coverage are evaluated independently of the model's generation. Taken together, the examples illustrate both the strengths of the interface, such as the family-constrained discovery of materials and rapid inspection of structurally equivalent entries, and its limitations, in particular with respect to approximate retrieval and imperfect enforcement of symbolic constraints, such as variables and chemical formulas. The generated queries and responses are fully accessible in the Supplementary Information and can be reproduced with the same dataset and model version.

\paragraph{Q1: Family-constrained Discovery of Top-conductivity Garnets} \label{sec:q1}
In the first query, we asked for the top five garnet-type solid electrolytes by ionic conductivity and requested basic metadata (identifier, composition, MP ID, Tier, Family, Temperature). The question described the family through three well-known members, \ce{Li7La3Zr2O12}, \ce{Li5La3Nb2O12} and \ce{Li5La3Ta2O12}, and gave no conductivity values. This is a typical exploratory task a domain user might perform when scanning a database for promising candidates within a structurally defined family, without having to write code or construct explicit filters.

For this query, with $k = 100$, the semantic retrieval behaved as intended, returning results from the FAISS index that were exclusively labeled as ``Garnet'', although this family accounts for only 7.5\% of the indexed entries and no filter was applied. This shows that the documents and embedding model are sufficient to isolate a chemically coherent subset from the full database. Within this retrieved subset, the deterministic ranking procedure selected five distinct entries with the highest conductivity.

Compared to the full set of garnet entries in the database, these five materials are all high-conductivity garnets. However, only 3 of 5 were in the strict global top 5 by conductivity. The other 2 entries were not present in the retrieved documents. This is expected when using a fixed-k nearest-neighbor search in embedding space. The query retrieves a local semantic neighborhood of garnets that match the question's phrasing, and deterministic ranking then selects the highest-conductivity entries within that group. Thus, this case shows a realistic usage pattern: the interface efficiently surfaces a small set of strong garnet candidates for further inspection but does not guarantee exhaustive coverage of all garnets in the database.

Despite this incomplete coverage, which missed 2 of the 5 global top entries, the generated answer singled out \ce{Li5La3Nb2O12} (LLNO) \cite{Zhao2018DenseMethod}, whose conductivity, on the order of $10^{-2}$ S cm$^{-1}$, is ``significantly higher than the other entries''. This agrees with the full dataset, where the three highest garnet conductivities belong to LLNO and \ce{Li5La3Ta2O12} (LLTa) \cite{Kotobuki2017ImprovementTa}, and points to \ce{Nb} and \ce{Ta} as promising elements for high-conductivity garnets. For every record, the answer also gave the identifiers and the Tier, and stated whether a temperature was reported. This context matters, since the interface always answers from the data and leaves known physical effects, such as the influence of temperature, to the user: the LLNO and LLTa values were measured at 393°C or above. A natural-language question was thus turned into a ranked shortlist in which every value can be traced to its database entry and MP structure.

This reinforces the intended division of roles in the case study. The curated database and the deterministic ranking layer are treated as the source of truth after retrieval. The language model serves as a convenience layer for summarizing a small, grounded set of entries. In practice, the interface already provides useful functionality for database exploration. Users who require strict global optimality can still fall back to direct queries on the structured database.

\paragraph{Q2: LLZO Cluster and Conductivity Spread at Fixed Structure}\label{sec:q2}
The second query focused on the garnet-type solid electrolyte \ce{Li7La3Zr2O12} (LLZO). The prompt asked to ``identify entries that clearly correspond to LLZO'', operationalized as records where the chemical formula is close to \ce{Li7La3Zr2O12}, small deviations in stoichiometry and closely related garnets allowed, and/or where Family = Garnet and best\textunderscore mpid corresponds to LLZO (mp-942733). The prompt then requested a short list of entries, together with a summary of the conductivity ranges and Tiers, and a comment on the benefits of having them mapped to a single Materials Project structure.

With $k = 80$, the semantic retrieval step returned a chemically coherent neighborhood dominated by LLZO (75 of the 80 entries) and LLZO-related garnets. The retrieved block contains numerous entries with the expected chemical formula and ID, covering conductivities from $10^{-2}$ S cm$^{-1}$ down to $10^{-9}$ S cm$^{-1}$ with more than half of the entries between $10^{-5}$ S cm$^{-1}$ and $10^{-3}$ S cm$^{-1}$.

The same neighborhood also includes chemically similar Nb- and Sn-containing garnets, \ce{Li5La3Nb2O12} and \ce{Li7La3Sn2O12}, and a Te-garnet, \ce{Li3Y3Te2O12}. Given that the question explicitly allowed ``small deviations in stoichiometry and closely related garnets'', this behavior is appropriate: the interface effectively expands the LLZO query into an LLZO-family cluster that matches common usage in the literature (Ta- and Nb-doped LLZO, \textit{etc.}).

The deterministic ranking by conductivity then operated as intended within this set. All values are taken directly from the curated dataset, and the RAG pipeline did not fabricate any compositions, MP IDs, or conductivity numbers.

The LLM answer correctly highlights several of these features. It reports that the conductivities for LLZO ``range from 1.200e-02 to 1.500e-04 S/cm, with most measurements concentrated between 1.000e-02 and 5.000e-04 S/cm'', and lists a set of ``Top Records'' that combines one Nb-garnet with strict LLZO entries, which shows that the interface generalizes from the exact composition to the broader ``LLZO-family'' cluster. One limitation appears when the model comments on data quality: it states that ``The Tiers for these measurements are all T4, indicating that they are all high-quality measurements'', which contradicts the project's definition (T1 is the highest confidence, T4 is the lowest). The Tier labels are correctly read from the retrieved rows, but their semantics are misinterpreted because the Tier scheme was not defined in the prompt.

Together, these observations reinforce three central points of the case study. First, the LLZO query showcases the main added value of the database itself: multiple heterogeneous experimental reports can be collapsed onto a single reference structure, making it straightforward to inspect the true multi-order-of-magnitude spread in the reported conductivities and their Tier annotations. Second, the semantic layer is useful: by allowing small stoichiometric deviations, the interface can pull in LLZO-related doped garnets that are often discussed together with LLZO in the literature, which is valuable for exploratory analysis. Third, project-specific categorical labels and naming conventions (such as the Tier scheme or the exact meaning of ``LLZO'') cannot be expected to be inferred by a language model without explicit definition. In practice, strict categorical distinctions are best enforced via structured database queries. The RAG interface should be understood as a tool for surfacing and narrating retrieved subsets, not for inferring the semantics of project-specific labels.

\paragraph{Q3: Temperature Coverage}\label{sec:q3}

In the first two queries (Q1 and Q2), the interface had access to plenty of grounded numerical information in the retrieved documents: conductivities, compositions, MP IDs, and Tier labels were all present, and we observed no evidence that the model invented values outside the database. However, those examples did not test what happens when the model is asked to reason about a field that is essentially empty in the relevant part of the dataset. Q3 was therefore designed explicitly as a stress test in such a corner case: \textit{can the system avoid hallucination and remain grounded when there is effectively no temperature information to support the requested analysis?}

Prior examination of the full database showed that this situation occurs naturally for measurement temperature: when all unflagged entries are globally ranked by conductivity, the first records with non-missing temperature values appear only at positions 165 and 171. This means that none of the top 60 conductors has a recorded measurement temperature - in this last question, we exploit this fact.

We biased the query towards materials with very high conductivity, such as \ce{Li10GeP2S12}, and set the retrieval parameter to $k = 60$, so that, by construction, the retrieved neighborhood would consist mainly of genuine high-conductivity entries but should contain no valid temperature values (unlike queries such as ``list entries with the highest measurement temperature''). Therefore, the goal was instead to probe behavior in the most challenging region, where the relevant field is systematically absent in the materials of interest, and to check whether, under these conditions, the model would hallucinate.

The retrieval and deterministic ranking behaved exactly as expected. The retrieved set and the ``Top Records'' block contained highly conductive materials, led by 15 LGPS-type records with $1.2 \times 10^{-2}$ to $2.5 \times 10^{-2}$ S cm$^{-1}$. For all these entries, the temperature field was marked as not available. This reflects a systematic pattern in the underlying literature: the most striking conductivity values are often reported without a clearly specified temperature, or in a form that cannot be captured as a single scalar metadata field. The database faithfully encodes this situation and does not attempt to infer or impute temperatures for such records.

The language model's answer did not attempt to patch this gap through fabrication. Faced with a retrieved set in which the requested field is effectively empty, the model neither hallucinated temperature values nor fabricated a temperature-based ranking. Instead, it explicitly remarked that the retrieved high-conductivity examples lack temperature values and concluded that a global temperature-centric comparison is not supported by the available data. In contrast to Q1 and Q2 - where the model had abundant grounded numbers and still had to be interpreted carefully - Q3 places the system in a situation where the only scientifically honest answer is essentially ``there is not enough temperature metadata here to do what you asked'', and the interface behaves conservatively rather than inventing details.

This query, therefore, serves as a deliberate scope and robustness test for the case study. The present pipeline is intentionally conductivity-centric: it treats temperature as optional contextual metadata and does not attempt to reconstruct missing measurement conditions. For analyses that genuinely require systematic temperature dependence, a different workflow would be needed, based on a pre-filtered subset with well-annotated temperatures and possibly additional manual curation. In the context of this work, Q3 makes that limitation explicit and, together with Q1 and Q2, shows that the retrieval-augmented interface remains grounded in the curated dataset both when it has rich numerical support and when it is confronted with a field that is systematically empty in the retrieved regime. This sets up the final discussion: the system is best understood as a semantic front-end for exploring the conductivity landscape defined by the database, while strict constraints and the interpretation of sparse metadata remain the responsibility of the structured layer and the user.

\section{Conclusions}

In this work we addressed a central bottleneck in data-driven solid-state electrolyte research: the lack of an explicit, machine-readable link between experimental ionic conductivity measurements and rigorously defined crystal structures. By harmonizing three open experimental resources (OBELiX, LiIon, and Shon \textit{et al.}) with the Materials Project, and by enforcing a transparent tiered matching scheme, we constructed a merged corpus in which every retained entry is associated with a unique MP identifier and a quantified level of structural confidence. This directly connects experimental performance data to the rich structural and computational descriptor space of a generalist materials database.

The resulting dataset comprises 3106 conductivity measurements mapped onto 303 distinct Materials Project entries, with 554 high-confidence records (T1–T3) and a larger, lower-confidence extension (T4). A systematic statistical analysis shows that the structurally assigned subset is dominated by the same families that underpin contemporary SSE research (garnet, NASICON-like, perovskite, LISICON/Thio-LISICON, argyrodite and related sulfide frameworks), while still including a chemically meaningful tail of halides, glasses/LIPON-type systems, thiophosphates, hydrides and other exploratory chemistries. The conductivity distributions span nearly twenty orders of magnitude and reproduce the expected hierarchy between oxide and sulfide frameworks, while the tier-resolved views confirm that, for Tiers 2--4, the matching confidence primarily reflects structural evidence rather than selectively enriching or excluding particular conductivity regimes; Tier 1 has more weight at lower conductivities because MP contains only fully ordered structures. These observations and the agreement of the medians with the curated room-temperature values provide a strong internal sanity check on the curation pipeline and indicate that the merged dataset can support structure-aware analysis without introducing obvious artifacts in the conductivity landscape.

At the same time, the statistical overview makes visible several real limitations of the current experimental record. Temperature metadata are present only for a small fraction of entries and are heavily concentrated near room temperature, which constrains rigorous Arrhenius-type analyses even though basic trends in the sign of the temperature dependence are recovered. Per-material coverage is broad but shallow: most Materials Project entries are associated with only a handful of experimental measurements, with a small number of compositions forming a long right tail of heavily studied systems. Finally, a substantial fraction of the original literature lacks standardized structural-family labels. The merged dataset therefore does not ``fix'' these gaps; instead, it quantifies them and separates a high-confidence structural core from a broader exploratory regime, so that downstream users can make informed choices about which parts of the data are appropriate for a given task.

As a proof of concept, we also demonstrated that the curated, MP-linked corpus can support a lightweight retrieval-augmented interface that answers family- and composition-specific queries while keeping all numerical reasoning grounded in the underlying database. The case study illustrates both the strengths and the limits of this approach: semantic retrieval and deterministic ranking provide an efficient way to surface chemically coherent subsets and high-conductivity candidates, while model responses remain constrained by the actual content of the dataset, especially in regimes where key metadata (such as temperature) are sparse. In this sense, the language model functions as a convenience layer on top of a well-defined scientific object, rather than as a substitute for the structured database itself.

Overall, the present work provides more than a single merged dataset: it offers a concrete and reproducible blueprint for unifying experimental property databases with large-scale materials repositories. The combination of explicit structural linkage, tiered match confidence and quantified statistical coverage yields a resource that is immediately useful for high-throughput screening, benchmarking and machine-learning model development, while simultaneously highlighting where additional experimental and curation efforts are most urgently needed. The same workflow can, in principle, be extended to other properties and materials classes, providing a path toward increasingly dense, structurally anchored experimental datasets for materials discovery.

\printcredits

\section*{List of abbreviations}
SSE: solid-state electrolyte; MP: Materials Project; MP-ID: Materials Project identifier; RAG: retrieval-augmented generation; LLM: large language model; SG: space group; CIF: Crystallographic Information File; ICSD: Inorganic Crystal Structure Database; DOI: digital object identifier; T1--T4: evidence tiers 1--4; LLZO: Li$_7$La$_3$Zr$_2$O$_{12}$ garnet; NASICON: sodium super-ionic conductor; LISICON: lithium super-ionic conductor; FAISS: Facebook AI Similarity Search.

\section*{Statements and Declarations}
\subsection*{Availability of data and materials}
The harmonized, tiered solid-state electrolyte conductivity dataset generated in this study is openly available in the project repository (\url{https://github.com/Iwakirito/sse-conductivity-pipeline}, release v1.1.0, directory \texttt{data/final}). The identifiers, tiers, links and flags added in this work are licensed under CC-BY-4.0, and the source values remain under the terms of their original publications. Each record carries its Materials Project identifier, evidence tier and the underlying match evidence (matching route, space-group relation and full candidate list), enabling independent verification of every structure linkage directly from the data. The complete source code implementing the data cleaning, harmonization, Materials Project matching, tier assignment and the retrieval-augmented query interface is openly available under the MIT license at \url{https://github.com/Iwakirito/sse-conductivity-pipeline}. The work also draws on three publicly available source datasets (OBELiX, the Liverpool Ionics dataset and Shon \textit{et al.} (2023)) and on the Materials Project, all openly accessible from their original repositories.
\subsection*{Competing interests}
The authors declare that they have no competing interests.
\subsection*{Funding}
This work was financially supported by Fundação para a Ciência e a Tecnologia, I.P./MECI through national funds: UI/BD/154743/2023 (DOI: 10.54499/UI/BD/154743/2023), LSRE-LCM, UID/50020/2025 (\url{https://doi.org/10.54499/UID/50020/2025}); and ALiCE, LA/P/0045/2020 (\url{https://doi.org/10.54499/LA/P/0045/2020}).
\subsection*{Authors' contributions}
Author contributions follow the CRediT taxonomy as listed above. All authors read and approved the final manuscript.
\subsection*{Acknowledgements}
Not applicable.
\subsection*{AI Use Declaration}
The embedding model and the language model of the query interface are part of the method and are described in Section 3.2.1. During the preparation of this work, the authors used AI assistants, including Claude (Anthropic, June to December 2026), to draft and edit parts of the text, to write parts of the code for data processing and figures, and to check the manuscript against the released data. The authors reviewed the output, edited it as needed, and take full responsibility for the content of this publication.

\bibliographystyle{cas-model2-names}

\bibliography{refs}

\end{document}